\documentclass[11pt,a4paper]{article}
\usepackage[a4paper,margin=20mm]{geometry}
\usepackage{lmodern}
\usepackage{microtype}
\usepackage{amsmath,amssymb,amsthm,mathtools}
\usepackage{booktabs,tabularx,array,caption}
\usepackage{xcolor}
\usepackage{tikz}
\usepackage{pgfplots}
\pgfplotsset{compat=1.18}
\usetikzlibrary{arrows.meta,positioning,calc,decorations.markings,shapes.geometric}
\usepackage{aliascnt}
\usepackage{hyperref}

\definecolor{linkblue}{RGB}{0,68,170}   
\definecolor{rootblue}{RGB}{0,68,170}   
\definecolor{rootred}{RGB}{204,22,22}   
\definecolor{rootgreen}{RGB}{0,136,55}  
\definecolor{rootgray}{RGB}{90,95,105}
\definecolor{softbg}{RGB}{245,248,252}

\newcommand{\bigboxtimes}{\mathop{\raisebox{-0.18ex}{\Large$\boxtimes$}}}
\newcolumntype{Y}{>{\raggedright\arraybackslash}X}

\hypersetup{
  colorlinks=true,
  linkcolor=linkblue,
  citecolor=linkblue,
  urlcolor=linkblue,
  pdftitle={Asymptotic Spectral Geometry and Unconditional Algebraic Circuit Lower Bounds for 3D State-Sum TQFT Cobordism Contraction},
  pdfauthor={Haoqian Pan and Chunxing Yan}
}

\makeatletter
\renewcommand{\eqref}[1]{\textcolor{linkblue}{\textup{\tagform@{\ref{#1}}}}}
\let\orig@cite\cite
\renewcommand{\cite}[1]{\textcolor{linkblue}{\orig@cite{#1}}}
\makeatother

\theoremstyle{plain}
\newtheorem{theorem}{Theorem}[section]

\newaliascnt{proposition}{theorem}
\newtheorem{proposition}[proposition]{Proposition}
\aliascntresetthe{proposition}

\newaliascnt{lemma}{theorem}
\newtheorem{lemma}[lemma]{Lemma}
\aliascntresetthe{lemma}

\newaliascnt{corollary}{theorem}
\newtheorem{corollary}[corollary]{Corollary}
\aliascntresetthe{corollary}

\theoremstyle{definition}
\newaliascnt{definition}{theorem}
\newtheorem{definition}[definition]{Definition}
\aliascntresetthe{definition}

\newaliascnt{assumption}{theorem}
\newtheorem{assumption}[assumption]{Axiomatic Input}
\aliascntresetthe{assumption}

\theoremstyle{remark}
\newaliascnt{remark}{theorem}

\aliascntresetthe{remark}

\ExplSyntaxOn
\NewDocumentCommand{\cref}{m}
 {
  \seq_set_from_clist:Nn \l_tmpa_seq {#1}
  \int_compare:nNnTF { \seq_count:N \l_tmpa_seq } = { 1 }
   { \textcolor{linkblue}{\autoref{#1}} }
   {
    \int_compare:nNnTF { \seq_count:N \l_tmpa_seq } = { 2 }
     {
      \textcolor{linkblue}{\autoref{\seq_item:Nn \l_tmpa_seq {1}}}
      \nobreakspace\textcolor{linkblue}{and}\nobreakspace
      \textcolor{linkblue}{\autoref{\seq_item:Nn \l_tmpa_seq {2}}}
     }
     {
      \int_zero:N \l_tmpa_int
      \seq_map_inline:Nn \l_tmpa_seq
       {
        \int_incr:N \l_tmpa_int
        \int_compare:nNnF { \l_tmpa_int } = { 1 }
         {
          \int_compare:nNnTF { \l_tmpa_int } = { \seq_count:N \l_tmpa_seq }
           { \textcolor{linkblue}{,~and}\nobreakspace }
           { \textcolor{linkblue}{,}\nobreakspace }
         }
        \textcolor{linkblue}{\autoref{##1}}
       }
     }
   }
 }
\NewDocumentCommand{\Cref}{m}{\cref{#1}}
\ExplSyntaxOff

\title{\textbf{\Large Asymptotic Spectral Geometry and Unconditional Algebraic\\Circuit Lower Bounds for 3D State-Sum TQFT Cobordism Contraction}}
\author{%
  Haoqian Pan\textsuperscript{1,2,$*$} \qquad Chunxing Yan\textsuperscript{3}\\[8pt]
  \parbox{0.94\linewidth}{\centering\footnotesize
    \textsuperscript{1}\textit{School of Mathematical Sciences, Key Laboratory of MEA (Ministry of Education) \& Shanghai Key Laboratory of PMMP, and Nantong Institute for Applied Mathematics and Artificial Intelligence, East China Normal University, Shanghai 200241, China}\\[3pt]
    \textsuperscript{2}\textit{China Communications Information \& Technology Group Co., Ltd., Beijing 101399, China}\\[3pt]
    \textsuperscript{3}\textit{School of Finance and Mathematics, Huainan Normal University, West Dongshan Road, Huainan, Anhui, 232038, China}%
  }%
}
\date{}

\begin{document}
\maketitle
{\renewcommand{\thefootnote}{\fnsymbol{footnote}}%
 \footnotetext[1]{Corresponding author. E-mail addresses: \href{mailto:52215500040@stu.ecnu.edu.cn}{\texttt{52215500040@stu.ecnu.edu.cn}} (H.~Pan), \href{mailto:cxyan@hnnu.edu.cn}{\texttt{cxyan@hnnu.edu.cn}} (C.~Yan).}}

\begin{abstract}
\noindent Evaluating $3$-dimensional state-sum and Reshetikhin--Turaev cobordism invariants reduces to contracting a multilinear tensor network. Although closed $3$-manifold evaluation for a fixed non-abelian modular category is $\#\mathsf{P}$-hard, quantitative exponential lower bounds can no longer rely on the recently refuted Exponential Time Hypothesis (ETH), while single-surface bipartite cuts miss multipartite frustration and gate-reusing cancellations. Here we connect $3$D TQFT cobordism tensors to $\mathrm{CAT}(0)$ asymptotic spectral geometry and arithmetic tensor geometry to establish unconditional contraction and division-free circuit lower bounds. After proving a relative-Pachner bulk-to-boundary spectral inequality and determining the exact asymptotic copy-conversion rate from equal-cut-rank projected cylinder sums to Seifert cobordisms $\Sigma_{0,3}\times S^1$, we construct connected Hopf-clasped handlebody complements $M_{m\cdot K_k}\subset S^3$ triangulable with $\Theta(kg)$ tetrahedra ($g=m(k-1)$). For odd $k\ge 3$, a vacuum-neck coordinate restriction $\Pi Z_{\mathcal{C}}(M_{K_k})$ (equal to $Z_{\mathcal{C}}(M_{K_k})$ when $\mathcal{C}$ is pointed) has maximum bipartite flattening rank $q^{(k^2-1)/4}$ and asymptotic rank $q^{k^2/4}$, inherited as a lower bound by $Z_{\mathcal{C}}(M_{K_k})$; for every fixed $k\ge 3$ and all sufficiently large $m$, any division-free circuit computing the formal boundary polynomial of $Z_{\mathcal{C}}(M_{m\cdot K_k})$ requires $\operatorname{C}_{\mathbb{C}}(Z_{\mathcal{C}}(M_{m\cdot K_k}))\ge q^{m(\eta_k-\varepsilon)}$ gates with $\eta_k=\max(\gamma(k),\frac{9}{8}(k-1)) > k-1$. We also evaluate the non-vacuum Fibonacci sector on $M_{K_3}$, the Type-III $\mathbb{F}_2$-determinant tensor on the Borromean exterior, and number-field two-error wire-length rigidity.\\[4pt]
\textbf{Keywords:} State-sum TQFT; Turaev--Viro invariants; Reshetikhin--Turaev cobordisms; asymptotic spectrum of tensors; $\mathrm{CAT}(0)$ spectral diversities; algebraic circuit complexity.\\
\textbf{MSC 2020:} 57K16, 68Q17, 81T45, 15A69.
\end{abstract}

\section{Introduction}\label{sec:intro}

\subsection{From 3-Manifold Surface Cuts to Tensor Contraction}

A central idea of $3$-dimensional topological quantum field theory (TQFT) is that topology can be computed locally by cutting manifolds into simple pieces. In the combinatorial state-sum approach of Turaev and Viro~\cite{TV92}, generalized by Barrett and Westbury~\cite{BW96} to any spherical fusion category $\mathcal{A}$ (including finite-group Dijkgraaf--Witten gauge theories~\cite{DW90,FQ93}), one triangulates a compact oriented $3$-manifold $M$, colors edges by simple objects of $\mathcal{A}$, assigns a quantum $6j$-symbol tensor to each tetrahedron, and sums over all internal colorings. In the surgery approach of Reshetikhin and Turaev~\cite{RT91,Tur94}, one instead associates a finite-dimensional complex vector space $\mathcal{H}_{\mathcal{C}}(\Sigma)$ to each closed oriented surface $\Sigma$ and a multilinear vector (the \emph{cobordism tensor})
\begin{equation}\label{eq:intro_cob}
Z_{\mathcal{C}}(M) \;\in\; \bigotimes_{a=1}^k \mathcal{H}_{\mathcal{C}}(\Sigma_a)
\end{equation}
to any $3$-manifold $M$ whose boundary $\partial M = \bigsqcup_{a=1}^k \Sigma_a$ consists of $k$ disjoint closed surfaces. When two $3$-manifolds $M_1$ and $M_2$ are glued along a shared surface $\Sigma$ to form $W = M_1 \cup_\Sigma M_2$, the closed-manifold invariant $Z_{\mathcal{C}}(W)$ is the bilinear contraction of their boundary tensors across $\mathcal{H}_{\mathcal{C}}(\Sigma)$. By the theorem of Balsam--Kirillov, Balsam, and Turaev--Virelizier~\cite{BK10,Bal10,TVir17}, the TVBW state sum for $\mathcal{A}$ coincides at both the closed-manifold and surface levels with the RT theory of its Drinfeld center $\mathcal{C}=\mathcal{Z}(\mathcal{A})$, and its boundary space $\mathcal{H}_{\mathcal{Z}(\mathcal{A})}(\Sigma)$ is the ground-state code space of the $2$D Levin--Wen string-net model~\cite{LW05,BAV09,KKR10}.

Understanding the computational cost of contracting these topological tensor networks is central to quantum topology, complexity theory, and quantum simulation~\cite{JVW90,FKW02,Kup15,AL17,Sam23}. Over a fixed scalar field and a \emph{fixed} category, Bridges and Samperton~\cite{BS25} established a tensor-network contraction dichotomy and posed the closed surgery-input Reshetikhin--Turaev dichotomy as Conjecture~2(b), and Galindo~\cite{Gal26} (Thms.~1.1 and~1.2) proved both closed-manifold classifications without assuming $\mathsf{FP}\neq\#\mathsf{P}$: for surgery-link inputs $W$, Reshetikhin--Turaev evaluation $Z_{\mathcal{C}}(W)$ lies in $\mathsf{FP}$ when $\mathcal{C}$ is pointed (every simple object is invertible) and is $\#\mathsf{P}$-hard otherwise; for triangulation inputs $W$, TVBW state-sum evaluation $|W|_{\mathcal{A}}$ lies in $\mathsf{FP}$ when the Drinfeld center $\mathcal{Z}(\mathcal{A})$ is pointed and is $\#\mathsf{P}$-hard otherwise, including Ising-level $\mathrm{TV}_4$~\cite{BMS18}.

\subsection{Two Obstacles to Quantitative Contraction Lower Bounds}

Knowing that closed-manifold evaluation is $\#\mathsf{P}$-hard does not determine the \emph{quantitative exponential base} needed to contract a family of $3$-manifolds. For a fixed level $r$ and a given $n$-tetrahedron triangulation of dual treewidth $w$, the dynamic programming algorithm of Burton, Maria, and Spreer~\cite{BMS18} sweeps a separating surface through $M$ in $O((r-1)^{6(w+1)}w^2\log r\cdot n)$ arithmetic operations; Maria and Purcell~\cite{MP19} proved that every closed hyperbolic $3$-manifold admits some triangulation of treewidth $w\le c\,\mathrm{Vol}(M)$, and Delaney, Maria, and Samperton~\cite{DMS25} gave first-Betti-number parameterized algorithms for Tambara--Yamagami categories. Proving unconditional exponential lower bounds, however, confronts two severe obstacles:
\begin{enumerate}
\item \textbf{Loss of ETH-based parameterized lower bounds.} Classical parameterized counting lower bounds (such as ETH-based barriers for subgraph counting and bounded-width contraction~\cite{CM14}) relied conditionally on the Exponential Time Hypothesis (ETH) for $3$-SAT. In late 2026, deterministic subexponential algorithms for $3$-SAT and $h$-CNF counting~\cite{OAI-ETH26,Zhou26} refuted classical ETH, leaving conditional $2^{\Omega(w)}$ barriers without foundation.
\item \textbf{Blindness of single-surface cuts to multipartite frustration and gate reuse.} Topological entanglement analyses based on JSJ torus decompositions~\cite{Ang26} or lattice-knot cuts~\cite{Oza26} slice $M = M_1 \cup_F M_2$ along one separating surface $F$ at a time, bounding $\operatorname{rank}(\operatorname{Flat}_F(Z_{\mathcal{C}}(M)))$ by $\dim\mathcal{H}_{\mathcal{C}}(F)$. Such bipartite cuts miss two phenomena. First, distinct $3$-body tensors can share identical matrix rank across every $1$-versus-$2$ cut while differing globally in multipartite cost. Second, Zhou~\cite{Zhou26} proved that division-free arithmetic circuits can strictly beat tensor rank via gate reuse and algebraic cancellation: for odd-cycle graph tensors $C_k$ ($k\ge 3$ odd), the asymptotic tensor-rank exponent grows linearly as $k-1+\frac{1}{4(k-2)}$ (\cite{Zhou26}, Cor.~5.20), whereas division-free circuits evaluate $C_k^{\boxtimes N}$ with constant exponent $9/4$ for every odd $k\ge 3$ (coinciding with rank at $k=3$). Likewise, adaptive mid-circuit measurements~\cite{TVV23} and MERA networks~\cite{KRV09} bypass geometric Lieb--Robinson light cones~\cite{BHV06}, making multipartite algebraic complexity the decisive bottleneck.
\end{enumerate}

\begin{table}[!htbp]
\centering
\caption{Summary of known upper bounds, prior lower-bound obstacles, and the unconditional results proved in this work.}
\label{tab:lit_overview}
\small
\begin{tabularx}{\linewidth}{>{\raggedright\arraybackslash}p{0.23\linewidth}YYY}
\toprule
\textbf{Topological Setting} & \textbf{Known Upper Bound} & \textbf{Prior Lower-Bound Gap} & \textbf{Unconditional Result Here} \\
\midrule
Triangulated bulk state sum ($n$ tetrahedra, treewidth $w$) & $O((r-1)^{6(w+1)}w^2\log r\cdot n)$ surface-sweep DP~\cite{BMS18} & ETH $2^{\Omega(w)}$ bounds invalidated; raw lattice tensors move-dependent & \cref{lem:framing_inv,prop:pachner_elim}: $2$-framing invariance \& relative-Pachner $\mathrm{CAT}(0)$ tetrahedral bound \\
\addlinespace[3pt]
Seifert piece $\Sigma_{0,k}\times S^1$ ($k\ge 3$ torus boundaries) & $S^1$ dimensional reduction + Verlinde fusion sum & Single torus cut gives rank $q$; ties with equal-cut-rank wire sums & \cref{thm:seifert,cor:seifert_sharp}: weighted GHZ diagonalization; sharp asymptotic copy cost $\frac{\log(2k'+1)}{\log(3(k')^{2/3})}$ \\
\addlinespace[3pt]
Connected handlebody complements $M_{K_k}$, $M_{m\cdot K_k}$ & Projected cut rank $\le q^{m\lfloor k^2/4\rfloor}$ (full if pointed) & Bipartite cuts miss odd-cycle frustration; dense basis changes cost $Q^2$ gates & \cref{lem:book_triang,thm:handlebody_main}: $\Theta(kg)$ triangulation; $\widetilde{\operatorname{R}}_{\mathbb{C}}\ge q^{k^2/4}$; single-$M$ $\operatorname{C}_{\mathbb{C}}\ge q^{m(\eta_k-\varepsilon)}$ ($\forall k\ge 3$, large $m$) \\
\addlinespace[3pt]
Hyperbolic $M_{\mathrm{Bor}}$ \& cyclotomic approximations & Local unitary depth $\Omega(L)$~\cite{BHV06}; adaptive shortcuts~\cite{TVV23} & Untwisted abelian DW is unentangled; basis transforms distort $2^q\mathbb{Z}$ divisibility & \cref{thm:borromean,thm:two_error}: Freed--Quinn $\mathbb{F}_2$-determinant spectrum; dual-trace two-error rigidity \\
\bottomrule
\end{tabularx}
\end{table}

\subsection{Main Results and Proof Ideas}

To overcome both obstacles without complexity conjectures, we connect $3$D cobordism tensors~\eqref{eq:intro_cob} to Euclidean/arithmetic tensor geometry and $\mathrm{CAT}(0)$ asymptotic spectral geometry~\cite{OAI-EUC26,Zhou26,BT26,OAI-ATG26} (\cref{tab:lit_overview}). Because several spectral realization preprints are recent, we isolate all external tensor-spectrum inputs in \cref{sec:prelim} as \cref{assump:spectral,assump:two_error}; every topological, categorical, combinatorial, and number-theoretic reduction in this paper is proved unconditionally from standard MTC and group-cohomology axioms.

Our analysis advances from elementary building blocks to frustrated $3$-manifolds in four interlocking steps:
\begin{enumerate}
\item \textbf{Bulk-to-boundary topological locking (\cref{sec:prelim}).} Chiral RT theories such as $SU(2)_r$ carry a $2$-framing anomaly, while raw bulk $6j$-networks change dimension under local triangulation moves. In \cref{lem:framing_inv}, we show that changing the bulk $2$-framing (with fixed boundary parametrization and Lagrangian subspaces) multiplies $Z_{\mathcal{C}}(M)$ by a nonzero scalar that leaves spectral prices unchanged and alters circuit size by at most $1$ gate. In \cref{prop:pachner_elim}, grouping all tetrahedral slots of each internal edge or triangle into one auxiliary site (\cref{fig:merged_sites}) turns relative Pachner invariance~\cite{Pac91,Cas95} into an additive $\mathrm{CAT}(0)$ tetrahedral lower bound above the invariant boundary price $p_\phi(Z_{\mathcal{A}}(M))$.
\item \textbf{Equal-cut-rank separation and sharp copy cost on Seifert pieces (\cref{sec:seifert}).} On $M_{\mathrm{Seif},k}=\Sigma_{0,k}\times S^1$, \cref{thm:seifert} diagonalizes $Z_{\mathcal{C}}(\Sigma_{0,k}\times S^1)$ into a full-rank weighted GHZ tensor and separates $\Sigma_{0,3}\times S^1$ ($q=2k'+1\ge 5$, e.g.\ $SU(2)_{2k'}$, $k'\ge 2$) from a direct sum $X_{\mathrm{pair}}$ of three rank-$k'$ projected cylinder wires sharing cut rank $2k'+1$; \cref{cor:seifert_sharp} then proves unconditionally via Tao's slice rank~\cite{BCC+17,CVZ23} and Strassen's matrix-multiplication subrank~\cite{Str87,Str91,WZ26} that $\widetilde{\operatorname{Q}}_{\mathbb{C}}(X_{\mathrm{pair}})=3(k')^{2/3}$ and the optimal copy-conversion rate $\lim_{N\to\infty}M_*(N)/N=\frac{\frac{3}{2}\log_2(2k'+1)}{\log_2 k'+\frac{3}{2}\log_2 3}$ from $X_{\mathrm{pair}}$ to $Z_{\mathcal{C}}(\Sigma_{0,3}\times S^1)$ is exact.
\item \textbf{Single-manifold topological reduction and formal-polynomial circuit bounds (\cref{sec:handlebody}).} Our central contribution (\cref{thm:handlebody_main}) reduces complete-graph circuit hardness to a \emph{single connected $3$-manifold} $M_{m\cdot K_k}\subset S^3$ in three unconditional steps, cleanly separated from the graph-tensor exponent supplied by Zhou~\cite{Zhou26}: first, we embed $k$ handlebodies $H_1,\dots,H_k$ clasped pairwise as $+1$-linked Hopf solid tori along $m\cdot K_k$ (\cref{fig:book_mg}) and cone a $\lceil k/2\rceil$-page open book to triangulate $M_{m\cdot K_k}$ with $\Theta(kg)$ tetrahedra ($g=m(k-1)$, \cref{lem:book_triang}); second, dual meridian pairing in a comb fusion-tree basis $\mathcal{B}_v$ (\cref{lem:coord_proj}) isolates $\Pi Z_{\mathcal{C}}(M_{m\cdot K_k})$ by zero-gate vacuum-neck coordinate selection on retained dimension $Q=q^g$ (versus full Verlinde dimension $\sum_{i\in\mathcal{I}}S_{0i}^{2-2g}$); third, Yates's staged Kronecker transform (\cref{lem:yates}) performs the $k$-leg modular $S^{-1}$ basis change on the formal boundary polynomial $f_{Z_{\mathcal{C}}(M_{m\cdot K_k})}$ in only $kg(2q-1)Q$ extra gates. Combining this reduction with a zero-gate three-terminal contraction (\cref{lem:three_term}) and Zhou's complete-graph circuit bounds~\cite{Zhou26} yields \cref{thm:handlebody_main}: for odd $k\ge 3$, $\Pi Z_{\mathcal{C}}(M_{K_k})$ has maximum flattening rank $q^{(k^2-1)/4}$ and asymptotic rank $q^{k^2/4}\le\widetilde{\operatorname{R}}_{\mathbb{C}}(Z_{\mathcal{C}}(M_{K_k}))$ (with $\Pi Z=Z$ whenever $\mathcal{C}$ is pointed, whereas on hexagonal $M_{K_3}$, \cref{prop:hex_fib} and \cref{fig:hex_fib_tangle} prove $Z=\Pi Z\oplus[c]$, $c\neq 0$, of full cut rank $5$ and exact asymptotic rank $2^{9/4}+1>5$ in $\mathrm{RT\text{-}Fib}$, doubling in $\mathrm{TV\text{-}Fib}$ to four blocks of single-leg ranks $16,4,4,1$ totaling $25$ and asymptotic rank $(2^{9/4}+1)^2>25$); and for \emph{every fixed $k\ge 3$} and \emph{all sufficiently large $m$}, $\operatorname{C}_{\mathbb{C}}(Z_{\mathcal{C}}(M_{m\cdot K_k}))\ge q^{m(\eta_k-\varepsilon)}$ with $\eta_k=\max(\gamma(k),\frac{9}{8}(k-1)) > k-1$ (\cref{fig:exponents}).
\item \textbf{Borromean exterior and cyclotomic two-error rigidity (\cref{sec:hyperbolic_adelic}).} On the hyperbolic Borromean rings exterior $M_{\mathrm{Bor}}$, \cref{thm:borromean} evaluates $(\mathbb{Z}/2)^3$ Type-III twisted Dijkgraaf--Witten theory via $0$-framed Dehn filling to $T^3$ (within the $8$-dimensional $\ell_a=0$ sector of the $22$-dimensional twisted torus space), proving the amplitude $(-1)^{\det_{\mathbb{F}_2}[m_1\mid m_2\mid m_3]}$, Freed--Quinn boundary-coboundary gauge invariance of singular values $\{4\sqrt{11},4\sqrt{3}^{\times 7}\}$, and axial projection onto $|\mathrm{CCZ}\rangle$. \cref{thm:two_error} establishes two-error planar rigidity (including multi-copy $X_{\mathrm{pair}}$ conversion via supremum price systems) and dual-trace coordinate transfer over arbitrary number fields with dyadic basis denominators.
\end{enumerate}

\subsection{Organization of the Paper}

\cref{sec:prelim} establishes cobordism conventions, $2$-framing invariance, spectral inputs, and merged-site bulk reduction. \cref{sec:seifert} proves Verlinde diagonalization and equal-cut-rank separation on $\Sigma_{0,k}\times S^1$. \cref{sec:handlebody} constructs $M_G$, proves the book-triangulation, Yates, and three-terminal lemmas, establishes \cref{thm:handlebody_main} and \cref{cor:closed_dp}, and evaluates the non-vacuum Fibonacci sector on $M_{K_3}$. \cref{sec:hyperbolic_adelic} treats the Borromean exterior and dual-trace two-error rigidity over number fields, and \cref{sec:open} discusses open problems.

\section{Preliminaries}\label{sec:prelim}

\subsection{Cobordism Tensors}

Let $\mathcal{A}$ be a spherical fusion category over $\mathbb{C}$ with finite simple-object set $\operatorname{Irr}(\mathcal{A})$, nonzero quantum dimensions $d_i=\dim_{\mathcal{A}}(V_i)\in\mathbb{C}^\times$ (fixing a square root $d_i^{1/2}\in\mathbb{C}^\times$ for each $i$), and nonzero global dimension $D_{\mathcal{A}}^2=\sum_{i\in\operatorname{Irr}(\mathcal{A})}d_i^2\neq 0$. Let $(M,\mathcal{T})$ be a compact oriented triangulated $3$-manifold equipped with a local vertex ordering (branching structure), orienting every edge and triangle. Partition the simplices into interior and boundary sets: $V_M=V_{\mathrm{int}}\sqcup V_\partial$, $E_M=E_{\mathrm{int}}\sqcup E_\partial$, and $F_M=F_{\mathrm{int}}\sqcup F_\partial$. For each triangle $f\in F_M$ with oriented boundary edges $(e_1,e_2,e_3)$, define the direct-sum multiplicity space
\begin{equation}\label{eq:face_space_def}
\mathcal{M}_f \;:=\; \bigoplus_{a,b,c\in\operatorname{Irr}(\mathcal{A})} \operatorname{Hom}_{\mathcal{A}}(V_c, V_a\otimes V_b)
\end{equation}
(adjusting $V_a,V_b,V_c$ according to the branching orientation of $f$), and extend each tetrahedral quantum $6j$-symbol $|t_L|^{\epsilon_t}$ ($\epsilon_t\in\{\pm 1\}$) by zero whenever a triangle basis vector $\mu_f\in\mathcal{M}_f$ does not match the three edge labels of $f$. On the boundary triangulation $\mathcal{T}_\partial$ of $\partial M=\bigsqcup_{a=1}^k\Sigma_a$, define the boundary state-sum space $\mathcal{H}_{\mathrm{TV},\mathcal{A}}(\Sigma_a,\mathcal{T}_\partial) := \bigl(\bigotimes_{e\in E_\partial(\Sigma_a)}\mathbb{C}^{|\operatorname{Irr}(\mathcal{A})|}\bigr)\otimes\bigl(\bigotimes_{f\in F_\partial(\Sigma_a)}\mathcal{M}_f\bigr)$. For a basis coloring $x_\partial=(\{i_e\}_{e\in E_\partial},\{\mu_f\}_{f\in F_\partial})$, the raw bordered TVBW state sum~\cite{TV92,BW96,BK10,Bal10,TVir17} is
\begin{equation}\label{eq:tvbw_sum}
Z_{\mathcal{T}}^{\mathrm{raw}}(M)(x_\partial) \;=\; D_{\mathcal{A}}^{-2|V_{\mathrm{int}}| - |V_\partial|} \!\!\sum_{\substack{e\in E_{\mathrm{int}}\mapsto i_e\in\operatorname{Irr}(\mathcal{A})\\ f\in F_{\mathrm{int}}\mapsto (\mu_f,\mu_f^*)}}\! \left(\prod_{e\in E_{\mathrm{int}}} d_{i_e}\right)\!\left(\prod_{e\in E_\partial} d_{i_e}^{1/2}\right)\!\left(\prod_{t\in T_M} |t_L|^{\epsilon_t}\right),
\end{equation}
where each $f\in F_{\mathrm{int}}$ sums over dual bases $\{(\mu_f,\mu_f^*)\}$ of the matching summand of $\mathcal{M}_f$ and $\mathcal{M}_f^*$. Giving boundary vertices and edges half-weights $D_{\mathcal{A}}^{-1}$ and $d_{i_e}^{1/2}$ ensures that gluing along $\Sigma_a$ multiplies $D_{\mathcal{A}}^{-1}\cdot D_{\mathcal{A}}^{-1}=D_{\mathcal{A}}^{-2}$ and $d_{i_e}^{1/2}\cdot d_{i_e}^{1/2}=d_{i_e}$, making the cylinder operator $P_{\Sigma_a}=Z^{\mathrm{raw}}(\Sigma_a\times[0,1]):\mathcal{H}_{\mathrm{TV},\mathcal{A}}(\Sigma_a,\mathcal{T}_\partial)\to\mathcal{H}_{\mathrm{TV},\mathcal{A}}(\Sigma_a,\mathcal{T}_\partial)$ an idempotent projector ($P_{\Sigma_a}^2=P_{\Sigma_a}$) onto the physical TQFT space~\cite{BK10,Bal10,TVir17}:
\begin{equation}\label{eq:cobordism_tensor}
Z_{\mathcal{A}}(M) \;:=\; \Bigl(\bigotimes_{a=1}^k P_{\Sigma_a}\Bigr) Z_{\mathcal{T}}^{\mathrm{raw}}(M) \;\in\; \bigotimes_{a=1}^k \operatorname{im}(P_{\Sigma_a}) \;\cong\; \bigotimes_{a=1}^k \mathcal{H}_{\mathcal{Z}(\mathcal{A})}(\Sigma_a).
\end{equation}

To treat TVBW state sums and chiral Chern--Simons/WZW theories together, let $\mathcal{C}$ be any modular tensor category over $\mathbb{C}$ with simple-object set $\mathcal{I}$, rank $q=|\mathcal{I}|\ge 2$, vacuum $0\in\mathcal{I}$, duality involution $i\mapsto i^*$ ($C_{ij}=\delta_{i,j^*}$), symmetric invertible $S$-matrix $S=(S_{ij})_{i,j\in\mathcal{I}}$ ($S_{00}=1/D_{\mathcal{C}}$), ribbon twists $\theta_i\in\mathbb{C}^\times$, and Gauss sums $p_\pm=\sum_{i\in\mathcal{I}}\theta_i^{\pm 1}d_i^2$ satisfying $p_+p_-=D_{\mathcal{C}}^2\neq 0$~\cite{Tur94}. Set $\kappa:=p_+/D_{\mathcal{C}}\in\mathbb{C}^\times$ (for unitary $\mathcal{C}$, $\kappa=e^{2\pi i c/8}\in U(1)$ where $c\in\mathbb{Q}/8\mathbb{Z}$ is the chiral central charge modulo $8$) and fix a cube root $\lambda_{\mathrm{frame}}\in\mathbb{C}^\times$ with $\lambda_{\mathrm{frame}}^3=\kappa$, corresponding for unitary $\mathcal{C}$ to fixing a rational lift $\hat{c}\in\mathbb{Q}$ of $c\bmod 8$ with $\lambda_{\mathrm{frame}}=e^{2\pi i \hat{c}/24}$ per elementary $2$-framing unit (whereas Turaev's surgical signature shift contributes $\kappa=\lambda_{\mathrm{frame}}^3$ per unit of $4$-manifold signature~\cite{Tur94,AT26}). Every Drinfeld center $\mathcal{C}=\mathcal{Z}(\mathcal{A})$ has $\kappa=1$ ($\lambda_{\mathrm{frame}}=1$) and is anomaly-free, whereas chiral theories such as $\mathrm{RT\text{-}Fib}$ ($\hat{c}=14/5$) and $SU(2)_r$ ($\hat{c}=3r/(r+2)$) require fixed parametrized extended boundary surfaces $(\Sigma_a,L_a)$ with Lagrangian subspaces $L_a\subset H_1(\Sigma_a;\mathbb{R})$, together with a bulk Atiyah $2$-framing $\sigma$ on $M$ extending a fixed boundary $2$-framing collar~\cite{RT91,Tur94}.

The following lemma shows that changing the bulk $2$-framing only rescales the cobordism tensor by a nonzero constant and leaves our spectral and circuit lower bounds unchanged.

\begin{lemma}\label{lem:framing_inv}
Let $\mathcal{C}$ be a modular tensor category with fixed anomaly root $\lambda_{\mathrm{frame}}\in\mathbb{C}^\times$, fix extended boundary surfaces $(\Sigma_a,L_a)$ ($L_a\subset H_1(\Sigma_a;\mathbb{R})$ Lagrangian) on $\partial M=\bigsqcup_{a=1}^k\Sigma_a$ ($k\ge 2$), and let $\sigma,\sigma'$ be two bulk $2$-framings on the compact connected oriented $3$-manifold $M$ extending the same boundary $2$-framing collar. Then $Z_{\mathcal{C}}(M,\sigma')=\lambda\, Z_{\mathcal{C}}(M,\sigma)$ for a nonzero scalar $\lambda=\lambda_{\mathrm{frame}}^{\Delta(\sigma',\sigma)}\in\mathbb{C}^\times$ ($\Delta(\sigma',\sigma)\in\mathbb{Z}$). Consequently, all bipartite flattening ranks, tensor rank $\operatorname{R}_{\mathbb{C}}$, asymptotic rank $\widetilde{\operatorname{R}}_{\mathbb{C}}$, Strassen spectral prices $p_\phi$ ($\phi\in\Phi_{k,\mathbb{C}}$), and asymptotic circuit size $\widetilde{\operatorname{C}}_{\mathbb{C}}$ are independent of $\sigma$, while $N$-copy circuit size satisfies $|\operatorname{C}_{\mathbb{C}}(Z_{\mathcal{C}}(M,\sigma')^{\boxtimes N})-\operatorname{C}_{\mathbb{C}}(Z_{\mathcal{C}}(M,\sigma)^{\boxtimes N})|\le 1$ for every $N\ge 1$.
\end{lemma}

\begin{proof}
With fixed boundary parametrization and Lagrangian data on $\partial M$, changing the interior $2$-framing from $\sigma$ to $\sigma'$ shifts the framing weight on the connected cobordism $M$ by $\lambda=\lambda_{\mathrm{frame}}^{\Delta(\sigma',\sigma)}$~\cite{Tur94,AT26}. Because $p_+p_-=D_{\mathcal{C}}^2\neq 0$, we have $\kappa\neq 0$ and $\lambda\in\mathbb{C}^\times$. Writing
\begin{equation}\label{eq:framing_rescale}
Z_{\mathcal{C}}(M,\sigma') \;=\; (\lambda I_1\otimes I_2\otimes\dots\otimes I_k) Z_{\mathcal{C}}(M,\sigma), \qquad Z_{\mathcal{C}}(M,\sigma) \;=\; (\lambda^{-1} I_1\otimes I_2\otimes\dots\otimes I_k) Z_{\mathcal{C}}(M,\sigma'),
\end{equation}
each tensor restricts locally to the other via invertible single-leg maps, so all flattening ranks, tensor ranks, asymptotic ranks, and Strassen spectral prices coincide. For any $N\ge 1$, the $N$-copy polynomials satisfy $f_{Z_{\mathcal{C}}(M,\sigma')^{\boxtimes N}} = \lambda^N\cdot f_{Z_{\mathcal{C}}(M,\sigma)^{\boxtimes N}}$; multiplying the output wire of an optimal circuit for $f_{Z_{\mathcal{C}}(M,\sigma)^{\boxtimes N}}$ by the field constant $\lambda^N\in\mathbb{C}^\times$ adds at most one $\times$ gate, proving $|\operatorname{C}_{\mathbb{C}}(Z_{\mathcal{C}}(M,\sigma')^{\boxtimes N})-\operatorname{C}_{\mathbb{C}}(Z_{\mathcal{C}}(M,\sigma)^{\boxtimes N})|\le 1$ and $\widetilde{\operatorname{C}}_{\mathbb{C}}(Z_{\mathcal{C}}(M,\sigma'))=\widetilde{\operatorname{C}}_{\mathbb{C}}(Z_{\mathcal{C}}(M,\sigma))$. Hereafter we fix the canonical $S^3$-induced $2$-framing on submanifolds of $S^3$ and the product $2$-framing on $\Sigma_{0,k}\times S^1$, suppressing $\sigma$.
\end{proof}

\subsection{Spectral Complexity}

Let $\mathbb{F}$ be a field and $T\in\bigotimes_{a=1}^k \mathbb{F}^{n_a}$ a $k$-th order tensor ($k\ge 2$). For $A\subseteq[k]$, $\operatorname{Flat}_A(T)$ denotes the matrix with row indices in $A$ and column indices in $[k]\setminus A$. A tensor $T\neq 0$ is \emph{concise} if $\operatorname{rank}(\operatorname{Flat}_{\{a\}}(T))=n_a$ for every $a\in[k]$. We write $S\preceq T$ (\emph{local restriction}) if $S=(A_1\otimes\dots\otimes A_k)T$ for linear maps $A_a:\mathbb{F}^{n_a}\to\mathbb{F}^{m_a}$, and $S\preceq_{\mathrm{coord}} T$ (\emph{coordinate restriction}) if each $A_a$ selects a subset of standard basis coordinates. The party-wise Kronecker product of $T$ and $T'$ is $T\boxtimes T'$, with $N$-th power $T^{\boxtimes N}$.

The next definition fixes our algebraic circuit model and asymptotic complexity invariants following Zhou~\cite{Zhou26}.

\begin{definition}\label{def:rank_circuit}
Associate to $T\in\bigotimes_{a=1}^k\mathbb{F}^{n_a}$ the formal set-multilinear polynomial in variable blocks $X_i=(X_{i,1},\dots,X_{i,n_i})$:
\begin{equation}\label{eq:poly_def}
f_T(X_1,\dots,X_k) \;=\; \sum_{(a_1,\dots,a_k)\in\prod_{i=1}^k [n_i]} T_{a_1,\dots,a_k} \prod_{i=1}^k X_{i,a_i}.
\end{equation}
The \emph{division-free arithmetic circuit complexity} $\operatorname{C}_{\mathbb{F}}(T)$ is the minimum number of binary gates ($+,-,\times$) in a division-free circuit over $\mathbb{F}[X_{1,1},\dots,X_{k,n_k}]$ with variable and field-constant leaves that computes $f_T$ formally (intermediate gates may be reused arbitrarily, and scalar multiplication counts as one $\times$ gate). Writing $\operatorname{R}_{\mathbb{F}}(T)$ for tensor decomposition rank and $\operatorname{Q}_{\mathbb{F}}(T):=\max\{d\ge 0: D_d([k])\preceq T\}$ for subrank (where $D_d([k])=\sum_{i=1}^d e_i^{\otimes k}$), the asymptotic rank, subrank, and circuit size are
\begin{equation}\label{eq:asymp_defs}
\widetilde{\operatorname{R}}_{\mathbb{F}}(T) = \lim_{N\to\infty} \operatorname{R}_{\mathbb{F}}\!\left(T^{\boxtimes N}\right)^{1/N}, \quad \widetilde{\operatorname{Q}}_{\mathbb{F}}(T) = \lim_{N\to\infty} \operatorname{Q}_{\mathbb{F}}\!\left(T^{\boxtimes N}\right)^{1/N}, \quad \widetilde{\operatorname{C}}_{\mathbb{F}}(T) = \limsup_{N\to\infty} \operatorname{C}_{\mathbb{F}}\!\left(T^{\boxtimes N}\right)^{1/N}.
\end{equation}
\end{definition}

Substituting field constants $c\in\mathbb{F}$ (such as $0$ or $1$) for input variables in \eqref{eq:poly_def} replaces variable leaves by constant leaves without adding gates; hence any coordinate restriction $S\preceq_{\mathrm{coord}} T$ or single-leg constant contraction $S=(I_{V_1}\otimes\dots\otimes I_{V_r}\otimes\ell_{r+1}\otimes\dots\otimes\ell_k)T$ ($\ell_j\in(\mathbb{F}^{n_j})^*$) satisfies $\operatorname{C}_{\mathbb{F}}(S)\le\operatorname{C}_{\mathbb{F}}(T)$ on a single copy. For a loopless multigraph $G=([k],E)$ and $q\ge 2$, the \emph{graph tensor} is $\mathsf{GT}_q(G)=\bigboxtimes_{e=\{u,v\}\in E(G)} E_{u,v}^{(q)}$ where $E_{u,v}^{(q)}=\sum_{i=1}^q e_i^{(u)}\otimes e_i^{(v)}$ is a two-site wire (tensored with $1$ elsewhere), while for any nonempty $I\subseteq[k]$ the multi-site shared diagonal tensor is $D_q(I)=\sum_{i=1}^q \bigotimes_{v\in I} e_i^{(v)}$. Strassen's asymptotic spectrum $\Phi_{k,\mathbb{F}}$ consists of all $\preceq$-monotone, $\boxtimes$-multiplicative, $\oplus$-additive maps $\phi$ normalized by $\phi(D_q([k]))=q$ ($\phi(0)=0$); we set $p_\phi(T):=\log_2\phi(T)$ for $T\neq 0$ and $p_\phi(0):=-\infty$.

We now state as modular axiomatic inputs the external spectral-geometry theorems used in our lower bounds~\cite{OAI-EUC26,Zhou26,BT26,OAI-ATG26}.

\begin{assumption}\label{assump:spectral}
For every field $\mathbb{F}$ (in particular $\mathbb{F}=\mathbb{C}$) and integer $k\ge 2$:
\begin{enumerate}
\item \emph{Compatible planar semiperimeter systems}~\cite{OAI-EUC26,BT26,OAI-ATG26}: Placing $k$ sites at $S=\{x_1,\dots,x_k\}\subset\mathbb{R}^2$ ($\operatorname{diam}(S)>0$) admits compatible padding-invariant spectral points $\phi_S\in\Phi_{k,\mathbb{F}}$ whose logarithmic price $H(T)=\delta_w(S)\log_2\phi_S(T)$, where $\delta_w(S)=\frac{1}{2}\operatorname{perim}(\operatorname{conv}(S))$ (equal to $\|x_u-x_v\|_2$ on a segment $\{x_u,x_v\}$ and $0$ on a point), satisfies $H(D_d(I))=\delta_w(I)\log_2 d$ for every $I\subseteq S$ and $w(\bigboxtimes_\nu D_{d_\nu}(I_\nu))=\sum_\nu \delta_w(I_\nu)\log_2 d_\nu$. We denote by $P(T):=\sup_H H(T)$ the pointwise supremum over all such compatible planar systems $H$ at placement $S$.
\item \emph{$\mathrm{CAT}(0)$ single-leg auxiliary elimination} (\cite{Zhou26}, Thm.~1.3, Def.~3.13): If $\phi\in\Phi_{k,\mathbb{F}}$ is realized in a complete $\mathrm{CAT}(0)$ spectral space, and a $(k+m)$-th order tensor $U\in(\bigotimes_{a=1}^k V_a)\otimes(\bigotimes_{r=1}^m W_r)$ maps to $T^{\mathrm{pad}}_{k+m,[k]} = \bigl((\bigotimes_{a=1}^k \widehat{P}_a)\otimes(\bigotimes_{r=1}^m \ell_r)\bigr)U$ under \emph{independent single-leg linear maps} $\widehat{P}_a:V_a\to V'_a$ and $\ell_r:W_r\to\mathbb{F}^1$, then $p_\phi(T)\le \beta_\phi(U):=\min_{\widehat{\phi}\in\operatorname{Ext}_m(\phi)} p_{\widehat{\phi}}(U)$ (trivially $-\infty\le\beta_\phi(U)$ if $T=0$).
\item \emph{Spectral duality and graph-tensor rank/circuit bounds} (\cite{Zhou26}, Thm.~1.8, Thm.~2.15, Thm.~2.20 Eq.~(6), Thm.~6.22 Eq.~(45), Cor.~6.24, and p.~123): By Strassen's spectral duality, every $k$-tensor $T$ satisfies $\widetilde{\operatorname{R}}_{\mathbb{F}}(T)=\max_{\phi\in\Phi_{k,\mathbb{F}}}\phi(T)$; for $k\ge 3$ and $q\ge 2$, $\widetilde{\operatorname{R}}_{\mathbb{F}}(\mathsf{GT}_q(K_k))=q^{k^2/4}$. At $k=3$, every concise $3$-tensor $T$ satisfies $\widetilde{\operatorname{C}}_{\mathbb{F}}(T)=\widetilde{\operatorname{R}}_{\mathbb{F}}(T)$ and $\operatorname{R}_{\mathbb{F}}(T)\le O(\operatorname{C}_{\mathbb{F}}(T))$, while $\operatorname{R}_{\mathbb{F}}(\mathsf{GT}_{q^L}(K_3))\ge q^{\frac{9}{4}L}$ for all $L\ge 1$, giving
\begin{equation}\label{eq:zhou_k3_finite}
\log_q\!\bigl(\operatorname{C}_{\mathbb{F}}\!\bigl(\mathsf{GT}_{q^L}(K_3)\bigr) + 1\bigr) \;\ge\; \frac{9}{4}L \;-\; O(1) \qquad (\forall\, L\ge 1).
\end{equation}
Moreover, setting $s_k=\lceil k/3\rceil$ and $\gamma(k):=\sqrt{k s_k(k-s_k)/2}$ (the minimum of the cut divergence $\sqrt{k a(k-a)/2}$ over the balanced-cut range $\lceil k/3\rceil \le a \le \lfloor 2k/3\rfloor$ of~\cite{Zhou26}, Cor.~6.24, for unit simplex vectors $(e_u-e_v)/\sqrt{2}$), the complete-graph tensor $\mathsf{GT}_q(m\cdot K_k)=\mathsf{GT}_{q^m}(K_k)$ satisfies the finite-multiplicity PSD circuit bound
\begin{equation}\label{eq:zhou_kk_finite}
\log_q\!\bigl(\operatorname{C}_{\mathbb{F}}\!\bigl(\mathsf{GT}_q(m\cdot K_k)\bigr) + 1\bigr) \;\ge\; m\,\gamma(k) \;-\; O_{k,q}\bigl(\sqrt{m} + 1\bigr) \qquad (\forall\, m\ge 1).
\end{equation}
\end{enumerate}
\end{assumption}

The second axiomatic input records both conclusions of the planar two-error wire-length theorem~\cite{OAI-ATG26,Oza26}.

\begin{assumption}\label{assump:two_error}
(\cite{OAI-ATG26}, Thm.~1.1 and Cor.~1.2) Let $Y=\bigboxtimes_\nu D_{d_\nu}(I_\nu)$ be an integral product of multi-site shared-index diagonals placed at a finite set $S\subset\mathbb{R}^2$ with planar cost $w(Y)=\sum_\nu \delta_w(I_\nu)\log_2 d_\nu$, and let $P(T)=\sup_H H(T)$ be the supremum over compatible planar systems from \cref{assump:spectral}(1). Suppose $Y^{\boxtimes N}=Z_N+G_N+L_N$ satisfies entrywise $Z_N\in 2^{-b_N}\mathbb{Z}$ ($b_N\in\mathbb{Z}_{\ge 0}$), $G_N\in 2^{q_N}\mathbb{Z}$ ($q_N\in\mathbb{Z}_{\ge 1}$, $b_N/q_N\to 0$), and $\|L_N\|_F/\|Y\|_F^N\to 0$:
\begin{enumerate}
\item The supremum planar price satisfies $\liminf_{N\to\infty} P(Z_N)/N \ge w(Y)$;
\item Whenever $Z_N$ is a sum of $r_N\le 2^{o(N)}$ $\mathbb{C}$-linear local restrictions of products of two-site wires $D_{d_e}(\{x_u,x_v\})$, at least one source wire product has weighted Euclidean length $\ge N\,w(Y)-o(N)$.
\end{enumerate}
\end{assumption}

\subsection{Bulk Reduction}

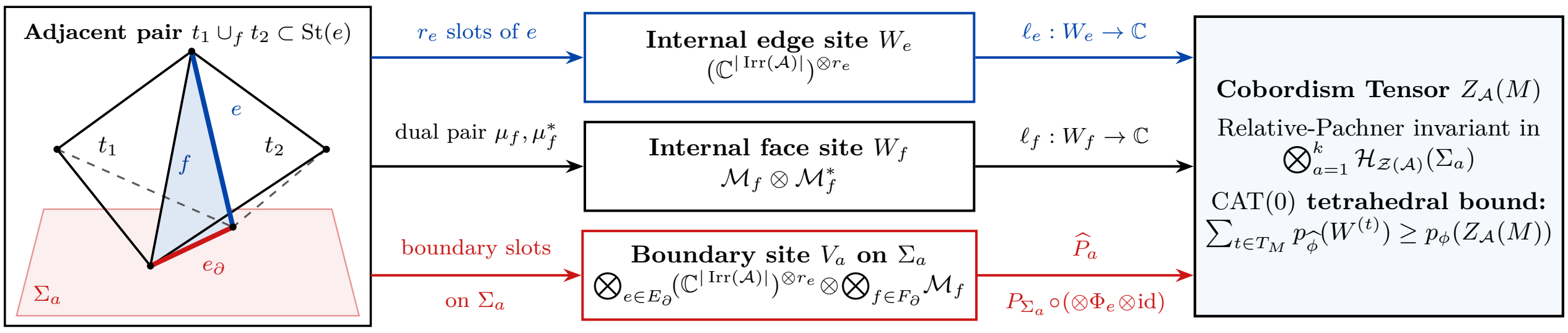
\begin{figure}[!htbp]
\centering
\resizebox{0.98\linewidth}{!}{%
\begin{tikzpicture}[
  hepbox/.style={draw=black, fill=white, line width=0.85pt, minimum width=50mm, minimum height=11.4mm, align=center, font=\footnotesize},
  outbox/.style={draw=black, fill=softbg, line width=0.95pt, minimum width=47mm, minimum height=38.5mm, align=center, font=\footnotesize},
  arr/.style={-{Stealth[length=2.3mm,width=1.7mm]}, line width=0.9pt}
]
  \begin{scope}[shift={(0,0)}]
    \draw[black, line width=0.8pt] (-0.35,-2.05) rectangle (4.35,2.05);
    \node[font=\scriptsize\bfseries, anchor=north west] at (-0.25, 1.98) {Adjacent pair $t_1\cup_f t_2\subset\operatorname{St}(e)$};

    \fill[rootred!7] (-0.20,-1.92) -- (4.20,-1.92) -- (3.85,-0.55) -- (0.15,-0.55) -- cycle;
    \draw[rootred!45, line width=0.55pt] (-0.20,-1.92) -- (4.20,-1.92) -- (3.85,-0.55) -- (0.15,-0.55) -- cycle;
    \node[font=\scriptsize\bfseries, color=rootred, anchor=south west] at (-0.12,-1.90) {$\Sigma_a$};

    \coordinate (v2) at (2.05, 1.48);
    \coordinate (v0) at (1.52,-1.28);
    \coordinate (v1) at (2.58,-0.78);
    \coordinate (vp) at (0.32, 0.22);
    \coordinate (vm) at (3.78, 0.22);

    \fill[rootblue!13] (v0) -- (v1) -- (v2) -- cycle;
    \draw[black!65, dashed, line width=0.7pt] (vp) -- (v1);
    \draw[black!65, dashed, line width=0.7pt] (vm) -- (v1);
    \draw[black, line width=0.85pt] (vp) -- (v2) -- (vm) -- (v0) -- (vp);
    \draw[black, line width=0.85pt] (v0) -- (v2);

    \draw[rootblue, line width=1.8pt] (v1) -- (v2);
    \node[font=\scriptsize\bfseries, color=rootblue, anchor=west] at (2.42, 0.72) {$e$};

    \draw[rootred, line width=1.8pt] (v0) -- (v1);
    \node[font=\scriptsize\bfseries, color=rootred, anchor=north west] at (2.05,-1.08) {$e_\partial$};

    \node[font=\footnotesize\bfseries, color=black] at (0.98, 0.26) {$t_1$};
    \node[font=\footnotesize\bfseries, color=black] at (3.12, 0.26) {$t_2$};
    \node[font=\scriptsize\bfseries, color=rootblue!85!black] at (1.96, 0.02) {$f$};

    \foreach \pt in {v0,v1,v2,vp,vm} {
      \fill[black] (\pt) circle (1.3pt);
    }
  \end{scope}

  \node[hepbox, draw=rootblue, line width=0.9pt] (we) at (9.60, 1.40) {\textbf{Internal edge site $W_e$}\\$(\mathbb{C}^{|\operatorname{Irr}(\mathcal{A})|})^{\otimes r_e}$};
  \node[hepbox, draw=black, line width=0.9pt]    (wf) at (9.60, 0.00) {\textbf{Internal face site $W_f$}\\$\mathcal{M}_f\otimes\mathcal{M}_f^*$};
  \node[hepbox, draw=rootred, line width=0.9pt]  (va) at (9.60,-1.40) {\textbf{Boundary site $V_a$ on $\Sigma_a$}\\$\bigotimes_{e\in E_\partial}\!(\mathbb{C}^{|\operatorname{Irr}(\mathcal{A})|})^{\otimes r_e}\!\otimes\!\bigotimes_{f\in F_\partial}\!\mathcal{M}_f$};

  \node[outbox] (out) at (17.30, 0.00) {\textbf{Cobordism Tensor $Z_{\mathcal{A}}(M)$}\\[3pt]Relative-Pachner invariant in\\$\bigotimes_{a=1}^k \mathcal{H}_{\mathcal{Z}(\mathcal{A})}(\Sigma_a)$\\[5pt]\textbf{$\mathrm{CAT}(0)$ tetrahedral bound:}\\$\sum_{t\in T_M} p_{\widehat{\phi}}(W^{(t)}) \ge p_\phi(Z_{\mathcal{A}}(M))$};

  \draw[arr, color=rootblue] (4.35, 1.40) -- node[above=2.0pt, font=\scriptsize, color=rootblue]{$r_e$ slots of $e$} (we.west);
  \draw[arr, color=black]    (4.35, 0.00) -- node[above=2.0pt, font=\scriptsize, color=black]{dual pair $\mu_f,\mu_f^*$} (wf.west);
  \draw[arr, color=rootred]  (4.35,-1.40) -- node[above=2.0pt, font=\scriptsize, color=rootred]{boundary slots} node[below=2.0pt, font=\scriptsize, color=rootred]{on $\Sigma_a$} (va.west);

  \draw[arr, color=rootblue] (we.east) -- node[above=2.0pt, font=\scriptsize, color=rootblue]{$\ell_e:W_e\to\mathbb{C}$} (out.west |- we.east);
  \draw[arr, color=black]    (wf.east) -- node[above=2.0pt, font=\scriptsize, color=black]{$\ell_f:W_f\to\mathbb{C}$} (out.west |- wf.east);
  \draw[arr, color=rootred]  (va.east) -- node[above=2.0pt, font=\scriptsize, color=rootred]{$\widehat{P}_a$} node[below=2.0pt, font=\scriptsize, color=rootred]{$P_{\Sigma_a}\!\circ\!(\otimes\Phi_e\!\otimes\!\mathrm{id})$} (out.west |- va.east);
\end{tikzpicture}%
}
\caption{Merged-site incidence encoding of a $3$D triangulation $\mathcal{T}$ (left shows two adjacent tetrahedra $t_1,t_2$ within the full cyclic link $\operatorname{St}(e)$ around $e\in E_{\mathrm{int}}$, sharing internal face $f\in F_{\mathrm{int}}$ and meeting $\Sigma_a$ along $e_\partial\in E_\partial(\Sigma_a)$): all $r_e$ edge slots of $e$ and both dual slots of $f$ are grouped into $W_e,W_f$ so bulk contraction acts as a strict single-leg product map $(\bigotimes_a \widehat{P}_a)\otimes(\bigotimes_e\ell_e)\otimes(\bigotimes_f\ell_f)$.}
\label{fig:merged_sites}
\end{figure}

In \cref{assump:spectral}(2), each auxiliary leg $W_r$ must be contracted by its own independent linear functional $\ell_r:W_r\to\mathbb{C}$; contracting two separate legs against each other via $\sum_i e_i^*\otimes e_i^*$ is not a product map. To encode \eqref{eq:tvbw_sum} so that every internal summation is a genuine single-leg functional, we group all tetrahedral slots meeting the same internal edge or triangle into one merged site (\cref{fig:merged_sites}).

Specifically, for any edge $e\in E_M$, let $r_e\ge 1$ be the number of tetrahedral edge slots incident to $e$ in $\mathcal{T}$. Using the direct-sum face spaces $\mathcal{M}_f$ of \eqref{eq:face_space_def}, assign to boundary component $\Sigma_a$ ($a\in[k]$) the unmerged boundary space
\begin{equation}\label{eq:bdry_space}
V_a \;:=\; \Bigl(\bigotimes_{e\in E_\partial(\Sigma_a)} (\mathbb{C}^{|\operatorname{Irr}(\mathcal{A})|})^{\otimes r_e}\Bigr)\otimes\Bigl(\bigotimes_{f\in F_\partial(\Sigma_a)}\mathcal{M}_f\Bigr),
\end{equation}
since every boundary triangle $f\in F_\partial(\Sigma_a)$ lies in uniquely one tetrahedron ($r_f=1$). Assign to each internal edge $e\in E_{\mathrm{int}}$ one merged auxiliary site $W_e:=(\mathbb{C}^{|\operatorname{Irr}(\mathcal{A})|})^{\otimes r_e}$, and to each internal triangle $f\in F_{\mathrm{int}}$ (shared by two tetrahedra) one merged auxiliary site $W_f:=\mathcal{M}_f\otimes\mathcal{M}_f^*$. Writing $m=|E_{\mathrm{int}}|+|F_{\mathrm{int}}|$, each tetrahedron $t\in T_M$ places its zero-extended $6j$-symbol tensor $W^{(t)}$ across its incident slots among these $k+m$ sites (and $1\in\mathbb{C}^1$ elsewhere), so the pre-contraction bulk tensor is a scalar multiple of a party-wise Kronecker product:
\begin{equation}\label{eq:merged_bulk}
U_{\mathcal{T}} \;:=\; D_{\mathcal{A}}^{-2|V_{\mathrm{int}}|-|V_\partial|} \bigboxtimes_{t\in T_M} W^{(t)} \;\in\; \Bigl(\bigotimes_{a=1}^k V_a\Bigr)\otimes\Bigl(\bigotimes_{e\in E_{\mathrm{int}}} W_e\Bigr)\otimes\Bigl(\bigotimes_{f\in F_{\mathrm{int}}} W_f\Bigr).
\end{equation}

The next proposition proves that $Z_{\mathcal{A}}(M)$ is independent of the interior branched triangulation and bounds the total $\mathrm{CAT}(0)$ tetrahedral price of \emph{every} interior triangulation below by the invariant boundary price $p_\phi(Z_{\mathcal{A}}(M))$.

\begin{proposition}\label{prop:pachner_elim}
Let $M$ be a compact oriented PL $3$-manifold with $k\ge 2$ connected boundary surfaces $\partial M=\bigsqcup_{a=1}^k \Sigma_a$ carrying a fixed branched boundary triangulation $\mathcal{T}_\partial$, and let $\mathcal{A}$ be a spherical fusion category. For every interior branched triangulation $\mathcal{T}$ extending $\mathcal{T}_\partial$ with merged bulk tensor $U_{\mathcal{T}}$ in \eqref{eq:merged_bulk}:
\begin{enumerate}
\item The tensor $Z_{\mathcal{T}}^{\mathrm{raw}}(M)\in\bigotimes_{a=1}^k \mathcal{H}_{\mathrm{TV},\mathcal{A}}(\Sigma_a,\mathcal{T}_\partial)$ is invariant under interior vertex re-branchings and all interior $2\leftrightarrow 3$ and $1\leftrightarrow 4$ bistellar moves fixing $\mathcal{T}_\partial$; hence $Z_{\mathcal{A}}(M)$ depends only on $(M,\partial M,\mathcal{T}_\partial)$ (and up to canonical natural isomorphism~\cite{Bal10,TVir17} only on $(M,\partial M)$), with $Z_{\mathcal{A}}(M^{\sqcup N}) = Z_{\mathcal{A}}(M)^{\boxtimes N}$;
\item Under \cref{assump:spectral}(2), every complete $\mathrm{CAT}(0)$ boundary spectral point $\phi\in\Phi_{k,\mathbb{C}}$ satisfies
\begin{equation}\label{eq:merged_price_lb}
\min_{\widehat{\phi}\in\operatorname{Ext}_m(\phi)} \sum_{t\in T_M} p_{\widehat{\phi}}\bigl(W^{(t)}\bigr) \;=\; \beta_\phi(U_{\mathcal{T}}) \;\ge\; p_\phi\bigl(Z_{\mathcal{A}}(M)\bigr),
\end{equation}
where the right-hand side $p_\phi(Z_{\mathcal{A}}(M))\in\{-\infty\}\cup[0,\infty)$ is a topological invariant of $(M,\partial M)$: it is finite ($p_\phi\ge 0$) whenever $Z_{\mathcal{A}}(M)\neq 0$ and strictly positive ($p_\phi > 0$) whenever $Z_{\mathcal{A}}(M)$ is entangled across $\partial M$ and $\phi(E_{u,v}^{(2)})>1$ for every distinct pair $u\neq v$ (since contracting $k-2$ legs of a non-product tensor leaves a matrix of rank $\ge 2$ on some pair $\{u,v\}$, which restricts locally to $E_{u,v}^{(2)}$; whereas $p_\phi=0$ on nonzero product tensors, and state sums can cancel to $Z_{\mathcal{A}}(M)=0$, e.g.\ twisted $\mathbb{Z}/2$ Dijkgraaf--Witten theory on $\mathbb{RP}^3$ minus two open $3$-balls, where $p_\phi(0)=-\infty$).
\end{enumerate}
\end{proposition}

\begin{proof}
(1) By Casali's relative bistellar theorem~\cite{Cas95} extending Pachner's theorem~\cite{Pac91} to PL manifolds with boundary, any two simplicial/PL triangulations of $M$ coinciding with $\mathcal{T}_\partial$ on $\partial M$ are connected by a finite sequence of interior $2\leftrightarrow 3$ and $1\leftrightarrow 4$ Pachner moves keeping $\mathcal{T}_\partial$ fixed. Under a spherical structure on $\mathcal{A}$, changing the local branching order on interior vertices leaves the normalized $6j$-contraction \eqref{eq:tvbw_sum} invariant via pivotal/spherical duality isomorphisms on $\mathcal{M}_f$~\cite{BW96,TVir17}. An interior $2\leftrightarrow 3$ move preserves $|V_{\mathrm{int}}|$ and \eqref{eq:tvbw_sum} by the Biedenharn--Elliott pentagon identity, while an interior $1\leftrightarrow 4$ move shifts $|V_{\mathrm{int}}|$ by $\pm 1$ and preserves \eqref{eq:tvbw_sum} by $6j$-orthogonality against $D_{\mathcal{A}}^{\mp 2}$~\cite{TV92,BW96,TVir17}. Applying $\bigotimes_{a=1}^k P_{\Sigma_a}$ in \eqref{eq:cobordism_tensor} yields $Z_{\mathcal{A}}(M)$ (changing $\mathcal{T}_\partial$ conjugates $\operatorname{im}(P_{\Sigma_a})$ by Balsam's canonical cylinder isomorphism~\cite{Bal10,TVir17}, preserving all ranks and spectral prices). On $M^{\sqcup N}$, simplex counts add and weights multiply across components, giving $Z_{\mathcal{A}}(M^{\sqcup N})=Z_{\mathcal{A}}(M)^{\boxtimes N}$.

(2) If $Z_{\mathcal{A}}(M)=0$, then $p_\phi(0)=-\infty$ and \eqref{eq:merged_price_lb} holds trivially (whereas if any $W^{(t)}=0$ then $U_{\mathcal{T}}=0$ and $Z_{\mathcal{A}}(M)=0$). Assume $Z_{\mathcal{A}}(M)\neq 0$ (hence $W^{(t)}\neq 0$ for all $t\in T_M$). On each boundary edge $e\in E_\partial(\Sigma_a)$, define the slot-fusion map $\Phi_e:(\mathbb{C}^{|\operatorname{Irr}(\mathcal{A})|})^{\otimes r_e}\to\mathbb{C}^{|\operatorname{Irr}(\mathcal{A})|}$ and boundary map $\widehat{P}_a:V_a\to\operatorname{im}(P_{\Sigma_a})$ by
\begin{equation}\label{eq:slot_fusion}
\Phi_e\bigl(e_{i_1}\otimes\dots\otimes e_{i_{r_e}}\bigr) \;:=\; \delta_{i_1=\dots=i_{r_e}}\, d_{i_1}^{1/2}\, e_{i_1}, \qquad \widehat{P}_a \;:=\; P_{\Sigma_a}\circ\Bigl(\bigotimes_{e\in E_\partial(\Sigma_a)}\Phi_e \otimes \mathrm{id}_{F_\partial(\Sigma_a)}\Bigr).
\end{equation}
On each internal edge site $W_e$ and internal face site $W_f=\mathcal{M}_f\otimes\mathcal{M}_f^*$, define the single-leg linear functionals
\begin{equation}\label{eq:aux_functionals}
\ell_e \;:=\; \sum_{i\in\operatorname{Irr}(\mathcal{A})} d_i\,(e_i^*)^{\otimes r_e} \;\in\; W_e^*, \qquad \ell_f \;:=\; \sum_{\mu} \mu^*\otimes\mu \;\in\; W_f^*.
\end{equation}
Applying the strict single-leg product map $\bigl(\bigotimes_{a=1}^k \widehat{P}_a\bigr)\otimes\bigl(\bigotimes_{e\in E_{\mathrm{int}}}\ell_e\bigr)\otimes\bigl(\bigotimes_{f\in F_{\mathrm{int}}}\ell_f\bigr)$ to $U_{\mathcal{T}}$ in \eqref{eq:merged_bulk} identifies all $r_e$ slots of each edge $e$, weights $E_{\mathrm{int}}$ by $d_{i_e}$ and $E_\partial$ by $d_{i_e}^{1/2}$, contracts dual bases on $F_{\mathrm{int}}$, and projects by $P_{\Sigma_a}$, yielding $Z_{\mathcal{A}}(M)^{\mathrm{pad}}_{k+m,[k]}$ as in \eqref{eq:tvbw_sum}--\eqref{eq:cobordism_tensor}. Since $D_{\mathcal{A}}^{-2|V_{\mathrm{int}}|-|V_\partial|}\neq 0$ leaves $p_{\widehat{\phi}}$ invariant and $\boxtimes$-multiplicativity makes $p_{\widehat{\phi}}$ additive across $\bigboxtimes_{t\in T_M} W^{(t)}$, we have $p_{\widehat{\phi}}(U_{\mathcal{T}})=\sum_{t\in T_M} p_{\widehat{\phi}}(W^{(t)})$. Applying \cref{assump:spectral}(2) yields \eqref{eq:merged_price_lb}.
\end{proof}

\section{Seifert Cobordisms}\label{sec:seifert}

Consider the Seifert-fibered manifold $M_{\mathrm{Seif},k}=\Sigma_{0,k}\times S^1$ ($k\ge 3$), where $\Sigma_{0,k}$ is a $2$-sphere minus $k$ open disks; orient $\partial\Sigma_{0,k}$ uniformly so that $\partial M_{\mathrm{Seif},k}=(\partial\Sigma_{0,k})\times S^1=\bigsqcup_{a=1}^k T^2_a$ carries consistent outward product parametrizations.

The following theorem shows that local modular transforms diagonalize $Z_{\mathcal{C}}(\Sigma_{0,k}\times S^1)$ into a weighted GHZ state, and uses planar perimeter diversity to separate $\Sigma_{0,3}\times S^1$ from an algebraic sum of projected pairwise cylinder wires sharing identical bipartite rank on every cut.

\begin{theorem}\label{thm:seifert}
Let $\mathcal{C}$ be a unitary modular tensor category of rank $q=|\mathcal{I}|\ge 2$. Equip each boundary torus $\mathcal{H}_{\mathcal{C}}(T^2_a)\cong\mathbb{C}^q$ with the dual basis $\{|j\rangle\}_{j\in\mathcal{I}}$ corresponding to gluing an oppositely oriented solid torus $D^2\times S^1$ carrying longitudinal core ribbon $V_j$ along $\{0\}\times S^1$ (reversing a boundary component's orientation replaces $|j\rangle$ by $|j^*\rangle=C|j\rangle$).
\begin{enumerate}
\item Setting $|\tilde{m}\rangle := \sum_{j\in\mathcal{I}} S_{jm}|j\rangle$ ($m\in\mathcal{I}$) and $A_1|m\rangle := S_{0m}^{k-2}|m\rangle$, the cobordism tensor satisfies
\begin{equation}\label{eq:verlinde_ghz}
Z_{\mathcal{C}}(\Sigma_{0,k}\times S^1) \;=\; \sum_{m\in\mathcal{I}} S_{0m}^{2-k}\, |\tilde{m}\rangle^{\otimes k}, \qquad \bigl(A_1 S^\dagger \otimes (S^\dagger)^{\otimes(k-1)}\bigr) Z_{\mathcal{C}}(\Sigma_{0,k}\times S^1) \;=\; D_q([k]),
\end{equation}
so $Z_{\mathcal{C}}(\Sigma_{0,k}\times S^1)$ is locally equivalent to $D_q([k])$ (and remains so after inserting $C$ on any reversed boundary legs), with rank $q$ across every nontrivial bipartition.
\item Let $k=3$ and $q=2k'+1\ge 5$ (for example, $SU(2)_{2k'}$ with $k'\ge 2$). Under $\mathbb{C}^{2k'+1}=\mathbb{C}^{k'}\oplus\mathbb{C}^{k'}\oplus\mathbb{C}^1$, define the algebraic sum $X_{\mathrm{pair}}:=W_{12}(k')+W_{23}(k')+W_{31}(k')$ of three rank-$k'$ subspace-projected, basis-relabeled cylinder wires (whereas an unprojected cylinder cobordism $T^2\times[0,1]$ has rank $q$), placed in disjoint coordinate blocks on each leg so $X_{\mathrm{pair}}=W_{12}(k')\oplus W_{23}(k')\oplus W_{31}(k')$ has matrix rank $2k'+1$ across all three nontrivial bipartitions. Under \cref{assump:spectral}(1) on a unit equilateral triangle $S\subset\mathbb{R}^2$ ($\delta_w(S)=3/2$), every compatible planar price $H$ satisfies the strict $A_1$-invariant gap
\begin{equation}\label{eq:seifert_gap}
H\!\bigl(Z_{\mathcal{C}}(\Sigma_{0,3}\times S^1)\bigr) - H(X_{\mathrm{pair}}) \;=\; \frac{3}{2}\log_2(2k'+1) - \left(\log_2 k' + \frac{3}{2}\log_2 3\right) \;=\; \frac{1}{2}\log_2\!\left(\frac{(2k'+1)^3}{27(k')^2}\right) > 0.
\end{equation}
Consequently, any asymptotic restriction $Z_{\mathcal{C}}(\Sigma_{0,3}\times S^1)^{\boxtimes N}\preceq X_{\mathrm{pair}}^{\boxtimes M_N}$ satisfies
\begin{equation}\label{eq:seifert_ratio}
\liminf_{N\to\infty} \frac{M_N}{N} \;\ge\; \frac{\frac{3}{2}\log_2(2k'+1)}{\log_2 k' + \frac{3}{2}\log_2 3} \;\xrightarrow{k'\to\infty}\; \frac{3}{2}.
\end{equation}
\end{enumerate}
\end{theorem}

\begin{proof}
(1) By definition of the dual filling basis $\{|j_a\rangle\}$, the $(j_1,\dots,j_k)$-coordinate of $Z_{\mathcal{C}}(\Sigma_{0,k}\times S^1)$ equals the closed-manifold RT invariant obtained by gluing $k$ solid tori carrying core loops $V_{j_1},\dots,V_{j_k}$ along the $S^1$ fiber into the $k$ boundary components of $\Sigma_{0,k}\times S^1$, producing $S^2\times S^1$ with $k$ parallel $S^1$ strands. By the RT dimension rule on $S^2\times S^1$ and the $k$-point Verlinde formula~\cite{Tur94}, this coordinate is
\begin{equation}\label{eq:verlinde_coeff}
\dim\operatorname{Hom}_{\mathcal{C}}(\mathbf{1}, V_{j_1}\otimes\dots\otimes V_{j_k}) \;=\; \sum_{m\in\mathcal{I}} S_{0m}^{2-k} \prod_{a=1}^k S_{j_a, m}.
\end{equation}
Summing \eqref{eq:verlinde_coeff} against $|j_1\rangle\otimes\dots\otimes|j_k\rangle$ factors $\sum_{j_a} S_{j_a,m}|j_a\rangle = |\tilde{m}\rangle$ on each leg, yielding the first equality in \eqref{eq:verlinde_ghz}. Since $\mathcal{C}$ is unitary, $S^\dagger S=I_q$ and $S_{0m}=d_m/D_{\mathcal{C}}>0$, so
\begin{equation}\label{eq:sdagger_act}
S^\dagger|\tilde{m}\rangle \;=\; \sum_{j,n\in\mathcal{I}} \overline{S_{jn}}\, S_{jm}\, |n\rangle \;=\; \sum_{n\in\mathcal{I}} (S^\dagger S)_{nm}\, |n\rangle \;=\; |m\rangle,
\end{equation}
and applying $A_1=\operatorname{diag}(S_{0m}^{k-2})$ on leg $1$ cancels $S_{0m}^{2-k}$ to give $D_q([k])$. (If leg $a$ has reversed orientation, $C^2=I_q$ replaces $S^\dagger$ by $S^\dagger C$.)

(2) Define $W_{12}(k')=\sum_{r=1}^{k'} |r\rangle\otimes|r\rangle\otimes|2k'+1\rangle$, $W_{23}(k')=\sum_{r=k'+1}^{2k'} |2k'+1\rangle\otimes|r\rangle\otimes|r\rangle$, and $W_{31}(k')=\sum_{r=1}^{k'} |k'+r\rangle\otimes|2k'+1\rangle\otimes|r\rangle$, each obtained from a cylinder cobordism $T^2\times[0,1]$ (tensored with a capped torus on the third leg) by projecting onto a $k'$-dimensional subspace and permuting basis indices. On every leg $a\in\{1,2,3\}$, the coordinate supports of $W_{12}(k')$, $W_{23}(k')$, and $W_{31}(k')$ partition $[2k'+1]$ into three pairwise disjoint blocks $\{1,\dots,k'\}\sqcup\{k'+1,\dots,2k'\}\sqcup\{2k'+1\}$, so $X_{\mathrm{pair}}=W_{12}(k')\oplus W_{23}(k')\oplus W_{31}(k')$ is an exact tensor direct sum whose $1|23$, $2|13$, and $3|12$ flattenings each have rank $k'+k'+1=2k'+1$. On the unit equilateral triangle $S\subset\mathbb{R}^2$ ($\delta_w(S)=3/2$), \cref{assump:spectral}(1) and \eqref{eq:verlinde_ghz} give $H(Z_{\mathcal{C}}(\Sigma_{0,3}\times S^1))=H(D_{2k'+1}(S))=\frac{3}{2}\log_2(2k'+1)$. Each two-site wire $W_{ab}(k')$ has $\delta_w(\{x_a,x_b\})=1$, so $H(W_{ab}(k'))=\log_2 k'$ and $\phi_S(W_{ab}(k'))=2^{H/\delta_w(S)}=(k')^{2/3}$. By direct-sum additivity of $\phi_S$,
\begin{equation}\label{eq:xpair_price}
\phi_S(X_{\mathrm{pair}}) \;=\; 3(k')^{2/3} \quad\Longrightarrow\quad H(X_{\mathrm{pair}}) \;=\; \frac{3}{2}\log_2\!\bigl(3(k')^{2/3}\bigr) \;=\; \log_2 k' + \frac{3}{2}\log_2 3.
\end{equation}
Subtracting \eqref{eq:xpair_price} from $\frac{3}{2}\log_2(2k'+1)$ and noting $(2k'+1)^3 - 27(k')^2 = (k'-1)^2(8k'+1) > 0$ for all $k'\ge 2$ proves \eqref{eq:seifert_gap}. Finally, $Z_{\mathcal{C}}(\Sigma_{0,3}\times S^1)^{\boxtimes N}\preceq X_{\mathrm{pair}}^{\boxtimes M_N}$ implies $N\,H(Z_{\mathcal{C}}(\Sigma_{0,3}\times S^1))\le M_N\,H(X_{\mathrm{pair}})$, giving \eqref{eq:seifert_ratio}.
\end{proof}

The next corollary shows that the asymptotic copy-conversion lower bound \eqref{eq:seifert_ratio} is attained by exact $\mathbb{C}$-linear local restrictions and holds unconditionally without \cref{assump:spectral}(1).

\begin{corollary}\label{cor:seifert_sharp}
In the setting of \cref{thm:seifert}(2) with $k'\ge 2$ and $q=2k'+1$, define the minimum exact copy cost $M_*(N):=\min\{M\in\mathbb{Z}_{\ge 1}: Z_{\mathcal{C}}(\Sigma_{0,3}\times S^1)^{\boxtimes N}\preceq X_{\mathrm{pair}}^{\boxtimes M}\}$. Unconditionally (without \cref{assump:spectral}(1)),
\begin{equation}\label{eq:xpair_sharp}
\widetilde{\operatorname{Q}}_{\mathbb{C}}(X_{\mathrm{pair}}) \;=\; 3(k')^{2/3}, \qquad \lim_{N\to\infty} \frac{M_*(N)}{N} \;=\; \frac{\log_2(2k'+1)}{\log_2\!\bigl(3(k')^{2/3}\bigr)} \;=\; \frac{\frac{3}{2}\log_2(2k'+1)}{\log_2 k' + \frac{3}{2}\log_2 3}.
\end{equation}
\end{corollary}

\begin{proof}
By \eqref{eq:verlinde_ghz}, $Z_{\mathcal{C}}(\Sigma_{0,3}\times S^1)$ is locally equivalent over $\mathbb{C}$ to $D_q:=D_q([3])$, so $M_*(N)=\min\{M:\operatorname{Q}_{\mathbb{C}}(X_{\mathrm{pair}}^{\boxtimes M})\ge q^N\}$. Expanding $X_{\mathrm{pair}}^{\boxtimes M}=(W_{12}(k')\oplus W_{23}(k')\oplus W_{31}(k'))^{\boxtimes M}$ yields $3^M$ word blocks $W_w=\bigboxtimes_{s=1}^M W_{w_s}(k')$ ($w\in\{12,23,31\}^M$); because distinct words differ at some position $s$ where the three summands occupy disjoint coordinate blocks on every leg, $\{W_w\}_w$ is a direct sum on all three legs. If $w$ has letter counts $(n_{12},n_{23},n_{31})$, its local support dimensions are $(k')^{M-n_{23}}$, $(k')^{M-n_{31}}$, and $(k')^{M-n_{12}}$, whose minimum is $(k')^{M-\max_{ab} n_{ab}(w)}\le (k')^{2M/3}$. Slicing each $W_w$ along its own smallest leg bounds Tao's slice rank by $\operatorname{SR}(X_{\mathrm{pair}}^{\boxtimes M})\le \sum_w (k')^{M-\max_{ab} n_{ab}(w)}\le (3(k')^{2/3})^M$ (giving slice-rank upper bounds $63\le 108$ at $k'=2, M=3$ and $5{,}595\le 11{,}664$ at $k'=2, M=6$); since $\operatorname{SR}$ is $\preceq$-monotone and $\operatorname{SR}(D_d)=d$~\cite{BCC+17,CVZ23}, $\operatorname{Q}_{\mathbb{C}}(X_{\mathrm{pair}}^{\boxtimes M})\le (3(k')^{2/3})^M$ for all $M\ge 1$.

Conversely, for $M=3t$ ($t\ge 1$), retain by coordinate projection only the $B_t:=\frac{(3t)!}{(t!)^3}$ balanced blocks $W_w$ with $n_{12}=n_{23}=n_{31}=t$ (e.g.\ $6$ blocks of $\mathrm{MM}_2$ at $M=3$ and $90$ blocks of $\mathrm{MM}_4$ at $M=6$ when $k'=2$). Within each balanced $W_w$, permuting factors locally to group equal letters identifies $W_w\cong W_{12}((k')^t)\boxtimes W_{23}((k')^t)\boxtimes W_{31}((k')^t) = \sum_{i,j,\ell=1}^{(k')^t}(e_i\otimes e_\ell)\otimes(e_i\otimes e_j)\otimes(e_j\otimes e_\ell)\cong\mathrm{MM}_{k'}^{\boxtimes t}$, where $\mathrm{MM}_{k'}=\langle k',k',k'\rangle$. By Strassen's asymptotic subrank theorem for matrix multiplication~\cite{Str87,Str91} (see also~\cite{WZ26}, Thm.~4.22), $\operatorname{Q}_{\mathbb{C}}(\mathrm{MM}_{k'}^{\boxtimes t})=(k')^{2t-o(t)}$. Because the $B_t$ balanced blocks have pairwise disjoint supports on all three legs, mapping them into disjoint output ranges concatenates their diagonals directly (requiring no subrank additivity), so Stirling's formula gives
\begin{equation}\label{eq:xpair_attain}
\operatorname{Q}_{\mathbb{C}}\!\bigl(X_{\mathrm{pair}}^{\boxtimes 3t}\bigr) \;\ge\; B_t\,\operatorname{Q}_{\mathbb{C}}\!\bigl(\mathrm{MM}_{k'}^{\boxtimes t}\bigr) \;=\; 3^{3t-o(t)}(k')^{2t-o(t)} \;=\; \bigl(3(k')^{2/3}\bigr)^{3t-o(t)}.
\end{equation}
Supermultiplicativity of $\operatorname{Q}_{\mathbb{C}}$ and Fekete's lemma imply that $\lim_{M\to\infty}\operatorname{Q}_{\mathbb{C}}(X_{\mathrm{pair}}^{\boxtimes M})^{1/M}$ exists and equals $A:=3(k')^{2/3}$. For any $0<\varepsilon<\ln A$ and all sufficiently large $N$, $\operatorname{Q}_{\mathbb{C}}(X_{\mathrm{pair}}^{\boxtimes M})\le A^M$ for all $M$ and $\operatorname{Q}_{\mathbb{C}}(X_{\mathrm{pair}}^{\boxtimes M})\ge(A e^{-\varepsilon})^M$ for all large $M$ yield $\frac{N\ln q}{\ln A}\le M_*(N)\le\bigl\lceil\frac{N\ln q}{\ln A-\varepsilon}\bigr\rceil$; letting $\varepsilon\downarrow 0$ proves \eqref{eq:xpair_sharp}.
\end{proof}

\section{Handlebody Complements}\label{sec:handlebody}

While $Z_{\mathcal{C}}(\Sigma_{0,k}\times S^1)$ separates equal-cut-rank tensors, a rank-$q$ diagonal tensor $D_q([k])$ can still be evaluated in $O(kq)$ gates. To force exponential circuit complexity on a \emph{single connected $3$-manifold}, we embed pairwise Hopf-link clasps between $k$ handlebodies removed from $S^3$.

\subsection{Construction and Book Triangulation}

\begin{figure}[!htbp]
\centering
\resizebox{0.98\linewidth}{!}{%
\begin{tikzpicture}[
  hub/.style={circle, draw=black, fill=white, line width=0.95pt, minimum size=9.2mm, inner sep=0.6pt, font=\scriptsize\bfseries},
  claspb/.style={circle, draw=rootblue, fill=white, line width=0.8pt, minimum size=6.2mm, inner sep=0.5pt, font=\scriptsize\bfseries, text=rootblue},
  claspr/.style={circle, draw=rootred, fill=white, line width=0.8pt, minimum size=6.2mm, inner sep=0.5pt, font=\scriptsize\bfseries, text=rootred}
]
  \begin{scope}[shift={(0,0)}]
    \fill[rootblue!5] (0.0, 0.16) rectangle (6.3, 2.82);
    \draw[rootblue!55, line width=0.75pt] (0.0, 0.16) rectangle (6.3, 2.82);
    \node[font=\scriptsize\bfseries, color=rootblue, anchor=north west] at (0.14, 2.73) {Wedge page $D_0$ ($p=0$)};

    \fill[rootred!5] (0.0,-3.46) rectangle (6.3,-0.16);
    \draw[rootred!55, line width=0.75pt] (0.0,-3.46) rectangle (6.3,-0.16);
    \node[font=\scriptsize\bfseries, color=rootred, anchor=south west] at (0.14,-3.36) {Wedge page $D_1$ ($p=1$)};

    \draw[black, line width=1.0pt] (-0.45,0) -- (6.65,0) node[right, font=\footnotesize\bfseries]{Spine $\gamma$};
    \node[hub] (b0) at (0.75,0) {$B_0^{\mathrm{hub}}$};
    \node[hub] (b1) at (2.35,0) {$B_1^{\mathrm{hub}}$};
    \node[hub] (b2) at (3.95,0) {$B_2^{\mathrm{hub}}$};
    \node[hub] (b3) at (5.55,0) {$B_3^{\mathrm{hub}}$};

    \node[claspb] (c01) at (1.55, 1.06) {$B_{01}$};
    \node[claspb] (c23) at (4.75, 1.06) {$B_{23}$};
    \node[claspb] (c13) at (3.95, 2.12) {$B_{13}$};
    \draw[rootblue, line width=1.05pt] (b0.north east) to[out=60,in=180] (c01.west);
    \draw[rootblue, line width=1.05pt] (c01.east) to[out=0,in=120] (b1.north west);
    \draw[rootblue, line width=1.05pt] (b2.north east) to[out=60,in=180] (c23.west);
    \draw[rootblue, line width=1.05pt] (c23.east) to[out=0,in=120] (b3.north west);
    \draw[rootblue, line width=1.05pt] (b1.north) to[out=78,in=180] (c13.west);
    \draw[rootblue, line width=1.05pt] (c13.east) to[out=0,in=102] (b3.north);

    \node[claspr] (c12) at (3.15,-0.96) {$B_{12}$};
    \node[claspr] (c02) at (2.35,-1.72) {$B_{02}$};
    \node[claspr] (c03) at (3.15,-2.48) {$B_{03}$};
    \draw[rootred, line width=1.05pt] (b1.south east) to[out=-60,in=180] (c12.west);
    \draw[rootred, line width=1.05pt] (c12.east) to[out=0,in=-120] (b2.south west);
    \draw[rootred, line width=1.05pt] (b0.south east) to[out=-68,in=180] (c02.west);
    \draw[rootred, line width=1.05pt] (c02.east) to[out=0,in=-105] (b2.south);
    \draw[rootred, line width=1.05pt] (b0.south) to[out=-82,in=180] (c03.west);
    \draw[rootred, line width=1.05pt] (c03.east) to[out=0,in=-98] (b3.south);
  \end{scope}

  \draw[-{Stealth[length=2.4mm]}, black!75, dashed, line width=0.85pt] (4.32, 2.18) to[out=16,in=160] (9.75, 1.72);

  \begin{scope}[shift={(12.15,0)}]
    \node[font=\footnotesize\bfseries, color=black] at (0, 2.64) {Clasp ball $B_{\{u,v\}}$ ($m$ parallel $+1$ Hopf links)};
    \draw[black, line width=0.95pt, fill=white] (0,0) circle (2.28cm);

    \draw[rootblue, line width=1.35pt] (-3.70, 0.0) -- (-1.68, 0.0);
    \node[font=\scriptsize\bfseries, color=rootblue] at (-3.04, 0.32) {from $B_u^{\mathrm{hub}}$};
    \draw[rootred, line width=1.35pt]  ( 3.70, 0.0) -- ( 1.68, 0.0);
    \node[font=\scriptsize\bfseries, color=rootred]  at ( 3.04, 0.32) {from $B_v^{\mathrm{hub}}$};

    \draw[rootblue, line width=1.1pt] (-1.68,-0.96) -- (-1.68, 0.96);
    \draw[rootred, line width=1.1pt]  ( 1.68,-0.96) -- ( 1.68, 0.96);

    \foreach \y in {0.92, -0.92} {
      \draw[rootblue, line width=1.05pt] (-1.68,\y) -- (-1.12,\y);
      \draw[rootred, line width=1.05pt]  ( 1.68,\y) -- ( 1.12,\y);

      \draw[rootblue, line width=1.25pt] (-0.42,\y) ellipse (0.70cm and 0.36cm);
      \draw[rootred, line width=1.25pt]  ( 0.42,\y) ellipse (0.70cm and 0.36cm);

      \draw[white, line width=3.8pt] ($(0.42,\y)+(112:0.70cm and 0.36cm)$) arc[start angle=112, end angle=146, x radius=0.70cm, y radius=0.36cm];
      \draw[rootred, line width=1.25pt] ($(0.42,\y)+(110:0.70cm and 0.36cm)$) arc[start angle=110, end angle=148, x radius=0.70cm, y radius=0.36cm];

      \draw[white, line width=3.8pt] ($(-0.42,\y)+(-68:0.70cm and 0.36cm)$) arc[start angle=-68, end angle=-34, x radius=0.70cm, y radius=0.36cm];
      \draw[rootblue, line width=1.25pt] ($(-0.42,\y)+(-70:0.70cm and 0.36cm)$) arc[start angle=-70, end angle=-32, x radius=0.70cm, y radius=0.36cm];

      \draw[-{Stealth[length=1.9mm,width=1.4mm]}, rootblue, line width=1.1pt] (-0.42,\y+0.36) -- (-0.50,\y+0.36);
      \draw[-{Stealth[length=1.9mm,width=1.4mm]}, rootred, line width=1.1pt]  ( 0.42,\y+0.36) -- ( 0.50,\y+0.36);
    }

    \node[font=\scriptsize\bfseries, color=rootblue] at (-0.82, 1.54) {$i_{u,e_1}$};
    \node[font=\scriptsize\bfseries, color=rootred]  at ( 0.82, 1.54) {$i_{v,e_1}$};
    \node[font=\scriptsize\bfseries, color=rootblue] at (-0.82,-1.54) {$i_{u,e_m}$};
    \node[font=\scriptsize\bfseries, color=rootred]  at ( 0.82,-1.54) {$i_{v,e_m}$};

    \node[font=\footnotesize\bfseries] at (0, 0.04) {$\vdots$};
    \node[font=\scriptsize, color=rootgray] at (0,-2.62) {Comb trunks \& necks carry vacuum $0\in\mathcal{I}$};
  \end{scope}
\end{tikzpicture}%
}
\caption{Geometric construction of $M_{m\cdot K_k}$ (illustrated at $k=4$, $P=\lceil 4/2\rceil=2$ pages, writing $B_{uv}:=B_{\{u,v\}}$): left, routing all $\binom{4}{2}=6$ vertex pairs without crossings across angular wedge pages $D_0$ ($\{0,1\},\{2,3\},\{1,3\}$) and $D_1$ ($\{1,2\},\{0,2\},\{0,3\}$) via $p(u,v)=\lfloor((u+v)\bmod k)/2\rfloor$; right, inside each ball $B_{\{u,v\}}$, incoming $1$-handles from $B_u^{\mathrm{hub}},B_v^{\mathrm{hub}}$ branch into $m$ $+1$-linked Hopf solid-torus pairs.}
\label{fig:book_mg}
\end{figure}
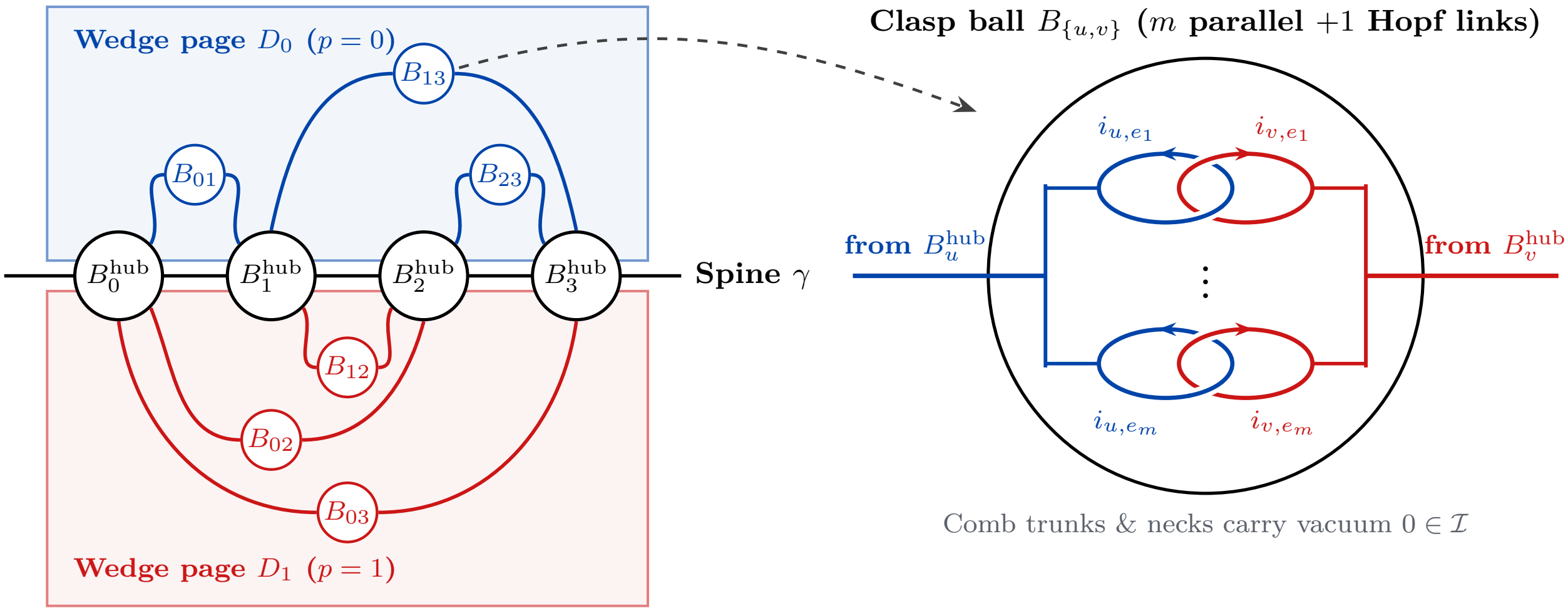

Let $G=([k],E)$ be a finite \emph{loopless} multigraph without isolated vertices, and let $d_v=\deg_G(v)\ge 1$. Place $|E|$ pairwise disjoint closed $3$-balls $\{B_e\}_{e\in E}$ in $S^3$. Inside each $\mathrm{int}(B_e)$ ($e=\{u,v\}\in E$, $u\neq v$), embed a standard $0$-framed oriented Hopf link $L_{+,e}$ of linking number $+1$, and thicken its two components into disjoint solid tori $V_{u,e}\sqcup V_{v,e}\subset\mathrm{int}(B_e)$. Next, place $k$ disjoint hub $3$-balls $B_1^{\mathrm{hub}},\dots,B_k^{\mathrm{hub}}$ outside $\bigsqcup_{e\in E} B_e$, and for each $v\in[k]$ attach $d_v$ pairwise disjoint, untwisted, unlinked $1$-handles ($D^2\times[0,1]$) connecting $B_v^{\mathrm{hub}}$ to $\{V_{v,e}\}_{e\ni v}$ (\cref{fig:book_mg}). This forms $k$ pairwise disjoint handlebodies $H_1,\dots,H_k\subset S^3$ of genera $d_1,\dots,d_k$. Removing their interiors defines the connected oriented $3$-manifold
\begin{equation}\label{eq:mg_def}
M_G \;:=\; S^3 \setminus \bigsqcup_{v=1}^k \mathrm{int}(H_v), \qquad \partial M_G \;=\; \bigsqcup_{v=1}^k (-\partial H_v) \;=\; \bigsqcup_{v=1}^k \Sigma_v,
\end{equation}
whose boundary consists of $k$ closed oriented surfaces $\Sigma_v$ of genus $g_v=d_v$, with full Verlinde dimension $\dim\mathcal{H}_{\mathcal{C}}(\Sigma_v)=\sum_{i\in\mathcal{I}}S_{0i}^{2-2d_v}$ (equal to $q^{d_v}$ when $\mathcal{C}$ is pointed, and strictly larger when $\mathcal{C}$ is non-pointed and $d_v\ge 2$). Under Turaev's convention~\cite{Tur94}, a $0$-framed $+1$-linked Hopf link $L_+(i,j)\subset S^3$ evaluates to $Z_{\mathcal{C}}(S^3;L_+(i,j))=S_{i,j}$ (reversing one orientation gives $S_{i,j^*}=(SC)_{i,j}$), while $n$ split links $L_1,\dots,L_n$ separated by $2$-spheres in $S^3$ satisfy
\begin{equation}\label{eq:split_link}
Z_{\mathcal{C}}\bigl(S^3;\; L_1\sqcup\dots\sqcup L_n\bigr) \;=\; S_{00}^{1-n} \prod_{s=1}^n Z_{\mathcal{C}}(S^3;\; L_s).
\end{equation}

The next lemma fixes an explicit trivalent comb fusion-tree basis $\mathcal{B}_v$ of $\mathcal{H}_{\mathcal{C}}(\partial H_v)$ and shows that retaining only the $Q_v=q^{d_v}$ vacuum-neck dual coordinates projects $Z_{\mathcal{C}}(M_G)$ directly onto a product of modular $S$-matrices without gate overhead.

\begin{lemma}\label{lem:coord_proj}
Let $\mathcal{C}$ be any modular tensor category of rank $q=|\mathcal{I}|\ge 2$, and let $G=([k],E)$ be a finite loopless multigraph without isolated vertices. Inside each handlebody $H_v$ ($v\in[k]$), choose a standard trivalent comb spine tree joining the $d_v$ handle loops $V_{v,e}$ through $d_v$ connecting $1$-handle necks to $B_v^{\mathrm{hub}}$ and fix a basis of $\operatorname{Hom}_{\mathcal{C}}(c,a\otimes b)$ at every trivalent vertex (canonical and $1$-dimensional whenever a neck carries $0$), yielding the RT fusion-tree basis $\mathcal{B}_v = \{|i_v\rangle : i_v=(i_{v,e})_{e\ni v}\in\mathcal{I}^{d_v}\} \sqcup \mathcal{B}_v^{\mathrm{nonvac}}$ of $\mathcal{H}_{\mathcal{C}}(\partial H_v)$, where $|i_v\rangle$ labels the loop cores $K_{v,e}\subset V_{v,e}$ by $i_{v,e}$ with vacuum $0\in\mathcal{I}$ on all $1$-handle necks and comb trunks, and $\mathcal{B}_v^{\mathrm{nonvac}}$ consists of all admissible fusion trees with at least one non-vacuum neck label ($\mathcal{B}_v^{\mathrm{nonvac}}=\varnothing$ whenever $\mathcal{C}$ is pointed or $d_v=1$). Then:
\begin{enumerate}
\item Dual meridian states $\psi_{j_v}\in\mathcal{H}_{\mathcal{C}}(-\partial H_v)$ ($j_v\in\mathcal{I}^{d_v}$) annihilate $\mathcal{B}_v^{\mathrm{nonvac}}$ and pair invertibly with $\{|i_v\rangle\}$ via $S_{00}^{1-d_v} S^{\otimes d_v}$, determining the explicit dual basis $\mathcal{B}_v^* = \{|i_v\rangle^* : i_v\in\mathcal{I}^{d_v}\}\sqcup(\mathcal{B}_v^{\mathrm{nonvac}})^*$;
\item Expanding $Z_{\mathcal{C}}(M_G)\in\bigotimes_{v=1}^k \mathcal{H}_{\mathcal{C}}(-\partial H_v)\cong\bigotimes_{v=1}^k\mathcal{H}_{\mathcal{C}}(\partial H_v)^*$ in $\bigotimes_{v=1}^k\mathcal{B}_v^*$ and retaining only the $q^{d_v}$ vacuum-neck coordinates $|i_v\rangle^*$ on each leg defines a coordinate restriction $\Pi Z_{\mathcal{C}}(M_G)\preceq_{\mathrm{coord}} Z_{\mathcal{C}}(M_G)$ (with $\Pi Z_{\mathcal{C}}(M_G)=Z_{\mathcal{C}}(M_G)$ whenever $\mathcal{C}$ is pointed) whose entries are
\begin{equation}\label{eq:hopf_prod}
\bigl(\Pi Z_{\mathcal{C}}(M_G)\bigr)_{i_1,\dots,i_k} \;=\; Z_{\mathcal{C}}(M_G)\Bigl(\bigotimes_{v=1}^k |i_v\rangle\Bigr) \;=\; S_{00}^{1-|E(G)|} \prod_{e=\{u,v\}\in E(G)} S_{i_{u,e},\, i_{v,e}}.
\end{equation}
\end{enumerate}
\end{lemma}

\begin{proof}
(1) Embed $H_v$ unknottedly in $S^3$ with complement $\overline{H}_v=S^3\setminus\mathrm{int}(H_v)$ ($\partial\overline{H}_v=-\partial H_v$). For $j_v=(j_{v,e})_{e\ni v}\in\mathcal{I}^{d_v}$, place $d_v$ disjoint $0$-framed meridian loops $\mu_{v,e}\subset\overline{H}_v$ colored $j_{v,e}$, oriented so that $(K_{v,e},\mu_{v,e})$ forms a $+1$-linked Hopf link inside a $3$-ball $U_{v,e}\subset S^3$ whose boundary $2$-sphere $\partial U_{v,e}$ cuts across the $e$-th $1$-handle neck. For any basis tree $b\in\mathcal{B}_v^{\mathrm{nonvac}}$, at least one neck $e$ carries a simple label $z_{v,e}\neq 0$; then $\partial U_{v,e}$ is pierced by a single strand $z_{v,e}$, so $\operatorname{Hom}_{\mathcal{C}}(\mathbf{1},V_{z_{v,e}})=0$ forces $(\psi_{j_v}, b)_{\partial H_v}=0$. On $\{|i_v\rangle\}$, all necks carry $0$, so \eqref{eq:split_link} with $n=d_v$ gives
\begin{equation}\label{eq:hopf_pairing_mat}
\bigl(\psi_{j_v},\; |i_v\rangle\bigr)_{\partial H_v} \;=\; S_{00}^{1-d_v} \prod_{e\ni v} S_{i_{v,e},\, j_{v,e}} \;=\; S_{00}^{1-d_v} \bigl(S^{\otimes d_v}\bigr)_{i_v,\, j_v}
\end{equation}
(reversing meridian orientations gives $SC$ with $\det(SC)=(\det S)(\det C)\neq 0$). Since $\det(S_{00}^{1-d_v}S^{\otimes d_v})=S_{00}^{(1-d_v)q^{d_v}}(\det S)^{d_v q^{d_v-1}}\neq 0$, applying $(S_{00}^{1-d_v}S^{\otimes d_v})^{-1}$ to $\{\psi_{j_v}\}$ constructs $\{|i_v\rangle^*\}$ vanishing on $\mathcal{B}_v^{\mathrm{nonvac}}$, while $(\mathcal{B}_v^{\mathrm{nonvac}})^*$ vanishes on $\{|i_v\rangle\}$.

(2) In $\bigotimes_{v=1}^k\mathcal{B}_v^*$, the coefficient of $Z_{\mathcal{C}}(M_G)$ at $\bigotimes_{v=1}^k|i_v\rangle^*$ is $Z_{\mathcal{C}}(M_G)(\bigotimes_{v=1}^k|i_v\rangle)$. Setting all coordinates in $(\mathcal{B}_v^{\mathrm{nonvac}})^*$ to $0$ yields $\Pi Z_{\mathcal{C}}(M_G)\preceq_{\mathrm{coord}} Z_{\mathcal{C}}(M_G)$ (and when $\mathcal{C}$ is pointed, $\sum_{i\in\mathcal{I}}S_{0i}^{2-2d_v}=q\cdot(q^{-1/2})^{2-2d_v}=q^{d_v}$, so $\mathcal{B}_v^{\mathrm{nonvac}}=\varnothing$ and $\Pi Z_{\mathcal{C}}(M_G)=Z_{\mathcal{C}}(M_G)$). Gluing $\bigsqcup_{v=1}^k H_v$ carrying $\bigotimes_{v=1}^k|i_v\rangle$ into $M_G$ yields $S^3$ containing $|E(G)|$ split $+1$-linked Hopf links inside $\{B_e\}_{e\in E(G)}$; applying \eqref{eq:split_link} with $n=|E(G)|$ gives \eqref{eq:hopf_prod}.
\end{proof}

To express our circuit lower bound relative to the triangulation size of $M_{m\cdot K_k}$, we avoid the $\Theta(m^2 k^4)$ crossings (as $k\to\infty$) of a generic planar projection. The next lemma cones a $\lceil k/2\rceil$-page open-book decomposition of $S^3$ (\cref{fig:book_mg}) to construct an explicit PL triangulation of $M_{m\cdot K_k}$ with $\Theta(mk^2)=\Theta(kg)$ tetrahedra.

\begin{lemma}\label{lem:book_triang}
For every $k\ge 3$ and $m\ge 1$, the connected $3$-manifold $M_{m\cdot K_k}$ (whose $k$ boundary surfaces each have genus $g=m(k-1)$) admits an explicit PL triangulation with $\Theta(m k^2) = \Theta(k g)$ tetrahedra.
\end{lemma}

\begin{proof}
Take the standard open-book decomposition of $S^3$ whose binding is an unknotted circle $\widehat{\gamma}\subset S^3$ bounding $P=\lceil k/2\rceil$ closed disk pages $D_0,\dots,D_{P-1}\subset S^3$ whose open interiors $\mathrm{int}(D_0),\dots,\mathrm{int}(D_{P-1})$ are pairwise disjoint and share only $\widehat{\gamma}=\partial D_p$~\cite{BK79}. Place $k$ disjoint intervals $I_0,\dots,I_{k-1}$ in cyclic order $0<1<\dots<k-1$ along a segment $\gamma\subset\widehat{\gamma}$, and assign each edge $\{u,v\}\in E(K_k)$ ($0\le u<v\le k-1$) to page $p(u,v):=\lfloor((u+v)\bmod k)/2\rfloor\in\{0,\dots,P-1\}$. Suppose two chords $\{a,c\}$ ($a<c$) and $\{b,d\}$ ($b<d$) crossed on the same disk page $D_p$; relabeling the two chords if needed, their endpoints along $\gamma$ satisfy $0\le a<b<c<d\le k-1$. Then $b-a\ge 1$ and $d-c\ge 1$ give $(b+d)-(a+c)\ge 2$, while $b\le c-1$, $d\le k-1$, and $a\ge 0$ give
\begin{equation}\label{eq:no_cross_ineq}
2 \;\le\; (b+d) - (a+c) \;\le\; (c-1) + (k-1) - 0 - c \;=\; k - 2.
\end{equation}
By \eqref{eq:no_cross_ineq}, $(b+d)\bmod k$ and $(a+c)\bmod k$ cannot be equal or cyclically adjacent modulo $k$, and in particular cannot lie in the same pair $\{2p,2p+1\}$, so $p(a,c)\neq p(b,d)$. Thus every page $D_p$ hosts at most $k-1$ pairwise disjoint, non-crossing arcs (at most $2$ endpoints per interval $I_v$, separated into distinct attachment points along $I_v$).

Reserve two fixed binding-rim vertices per hub interval $I_v$ on $\widehat{\gamma}$ ($O(k)$ common rim edges reused across all $P$ pages, with no extra vertices added on $\widehat{\gamma}$). Inside each page interior $\mathrm{int}(D_p)$, separate the at most two arcs incident to $I_v$ at page-specific interior vertices just outside $I_v$, and place a bounded-degree $2$-disk clasp marker $C_{\{u,v\}}\subset\mathrm{int}(D_p)$ on each assigned arc; by Euler's formula, triangulating the planar faces on $D_p$ uses $O(k)$ triangles sharing the common rim $\widehat{\gamma}$. Removing $\bigcup_{p=0}^{P-1} D_p$ from $S^3$ leaves $P$ open $3$-balls $W_0,\dots,W_{P-1}$ whose closures have $O(k)$-triangle $2$-sphere boundaries $\partial\overline{W}_p = D_p\cup_{\widehat{\gamma}} D_{(p+1)\bmod P}$; coning each $\partial\overline{W}_p$ to one apex $a_p\in W_p$ gives a simplicial triangulation of $S^3$ of size $P\cdot O(k)=O(k^2)$ in which $I_0,\dots,I_{k-1}$ and the separated arch cores meet only at the reserved hub ports. Taking two barycentric subdivisions ($\le 24^2=576$ sub-tetrahedra per simplex) defines regular-neighborhood PL $3$-balls $B_v^{\mathrm{hub}}$ around $I_v$, $1$-handle tubes along the separated arch segments, and bounded-size two-port clasp $3$-balls $B_{\{u,v\}}$ around $C_{\{u,v\}}$ whose interiors are pairwise disjoint and which meet one another only along designated triangulated $2$-disk ports on their boundary $2$-spheres. Although $\partial B_v^{\mathrm{hub}}$ meets $k-1$ outgoing $1$-handle ports across the pages, charging every exterior simplex outside $\bigsqcup B_{\{u,v\}}$ to its ambient subdivided tetrahedron bounds the exterior of $\bigsqcup_{v=0}^{k-1} B_v^{\mathrm{hub}}$, the $1$-handle interiors, and $\bigsqcup B_{\{u,v\}}$ by $O(k^2)$ tetrahedra. Finally, each $\partial B_{\{u,v\}} = D_u\cup A_{\{u,v\}}\cup D_v$ carries a fixed two-port $2$-sphere triangulation consisting of two $0$-framed attaching port disks $D_u,D_v$ (framed by the collar of $D_p$) and the complementary outer annulus $A_{\{u,v\}}$. Fix once a triangulated parent $3$-ball template containing two disjoint interior child $3$-balls whose three boundary $2$-spheres all carry that identical two-port triangulation, with the region between the parent sphere and the two child spheres triangulated around two disjoint $1$-to-$2$ handlebody branching tubes routing $D_u$ and $D_v$ to the two child spheres. Nesting $m-1$ copies of this splitting template inside $B_{\{u,v\}}$ keeps the outer boundary $\partial B_{\{u,v\}}$ fixed while creating $m$ interior leaf $3$-balls ($0$ splits when $m=1$), and filling each leaf ball with one identical constant-size $0$-framed $+1$-Hopf clasp block (\cref{fig:book_mg}, right) uses $O(m)$ tetrahedra per pair $\{u,v\}$. Summing yields
\begin{equation}\label{eq:tet_count}
|T(M_{m\cdot K_k})| \;=\; O(k^2) + \binom{k}{2} O(m) \;=\; O(mk^2) \;=\; O(kg),
\end{equation}
matching the boundary Euler-characteristic lower bound $\frac{1}{2}\sum_{v=0}^{k-1}|\chi(\Sigma_v)| = k(g-1) = \Omega(kg)$.
\end{proof}

\subsection{Rank and Circuit Bounds}

Converting the $S$-matrix product \eqref{eq:hopf_prod} into $\mathsf{GT}_q(m\cdot K_k)$ on a single manifold ($N=1$) applies a local basis change on each retained space of per-leg dimension $Q=q^g$ ($g=m(k-1)$). A dense $Q\times Q$ matrix multiplication on each leg would cost $k Q^2 = k q^{2g}$ gates and swamp the lower bound; the next lemma uses Yates's Kronecker stage factorization to reduce the total $k$-leg overhead to $kg(2q-1)q^g$ gates.

\begin{lemma}\label{lem:yates}
Let $T\in\bigotimes_{v=1}^k \mathbb{C}^{q^{L_v}}$ and $T' = \bigl(\bigotimes_{v=1}^k M_v\bigr)T$, where each local map $M_v = \bigotimes_{r=1}^{L_v} A_{v,r}$ is a Kronecker product of $L_v$ matrices $A_{v,r}\in\mathbb{C}^{q\times q}$. Under \cref{def:rank_circuit}, we have
\begin{equation}\label{eq:yates_bound}
\operatorname{C}_{\mathbb{C}}(T') \;\le\; \operatorname{C}_{\mathbb{C}}(T) \;+\; \sum_{v=1}^k L_v\, q^{L_v - 1}(2q^2 - q).
\end{equation}
\end{lemma}

\begin{proof}
By \eqref{eq:poly_def}, $f_{T'}(Y_1,\dots,Y_k) = f_T(M_1^{\mathsf{T}} Y_1,\dots,M_k^{\mathsf{T}} Y_k)$, where $(\cdot)^{\mathsf{T}}$ is the ordinary matrix transpose. Computing $X_v = M_v^{\mathsf{T}} Y_v$ for all $v\in[k]$ and feeding $(X_1,\dots,X_k)$ into an optimal circuit for $f_T$ computes $f_{T'}$. Factoring $M_v^{\mathsf{T}}$ into $L_v$ sparse stages gives
\begin{equation}\label{eq:yates_stages}
M_v^{\mathsf{T}} \;=\; \prod_{r=1}^{L_v} \Bigl(I_{q^{r-1}} \otimes A_{v,r}^{\mathsf{T}} \otimes I_{q^{L_v - r}}\Bigr).
\end{equation}
At stage $r\in[L_v]$, $I_{q^{r-1}}\otimes A_{v,r}^{\mathsf{T}}\otimes I_{q^{L_v-r}}$ multiplies $A_{v,r}^{\mathsf{T}}\in\mathbb{C}^{q\times q}$ against $q^{L_v-1}$ disjoint length-$q$ fibers. Each length-$q$ product uses $q^2$ multiplications and $q(q-1)$ additions, totaling $2q^2-q$ gates; summing over $q^{L_v-1}$ fibers, $L_v$ stages, and $v\in[k]$ proves \eqref{eq:yates_bound}.
\end{proof}

While the balanced-cut PSD exponent $\gamma(k)$ in \eqref{eq:zhou_kk_finite} exceeds $k-1$ for $k\ge 7$, $\gamma(5)=\sqrt{15}<4$. Following the asymptotic $\frac{9}{8}(k-1)$ reduction noted by Zhou (\cite{Zhou26}, p.~123, after Thm.~6.25), the next lemma tracks the explicit finite-$m$ floor loss $L=m+(k-3)\lfloor m/2\rfloor$ under zero-gate single-leg constant substitutions so the bound transfers directly to a single connected $3$-manifold $M_{m\cdot K_k}$ for every $k\ge 3$.

\begin{lemma}\label{lem:three_term}
For every $k\ge 3$, $q\ge 2$, and $m\ge 1$, setting $L := m + (k-3)\lfloor m/2\rfloor$, there exist $\{0,1\}$-valued linear functionals $\ell_4,\dots,\ell_k\in(\mathbb{C}^{q^{m(k-1)}})^*$ and coordinate projections $\pi_1,\pi_2,\pi_3:\mathbb{C}^{q^{m(k-1)}}\to\mathbb{C}^{q^{2L}}$ such that $(\pi_1\otimes\pi_2\otimes\pi_3\otimes\ell_4\otimes\dots\otimes\ell_k)\mathsf{GT}_q(m\cdot K_k) = \mathsf{GT}_{q^L}(K_3)$, and hence
\begin{equation}\label{eq:three_term_circuit}
\operatorname{C}_{\mathbb{C}}\!\bigl(\mathsf{GT}_q(m\cdot K_k)\bigr) \;\ge\; \operatorname{C}_{\mathbb{C}}\!\bigl(\mathsf{GT}_{q^L}(K_3)\bigr).
\end{equation}
\end{lemma}

\begin{proof}
Set $a:=\lfloor m/2\rfloor\ge 0$ (so $2a\le m$). At each auxiliary vertex $w\in\{4,\dots,k\}$, partition $2a$ of its $m$ edges to vertex $1$ into $E_{1w}^{(12)}\sqcup E_{1w}^{(13)}$ ($|E_{1w}^{(12)}|=|E_{1w}^{(13)}|=a$), $2a$ of its $m$ edges to vertex $2$ into $E_{2w}^{(12)}\sqcup E_{2w}^{(23)}$ ($a$ each), and $2a$ of its $m$ edges to vertex $3$ into $E_{3w}^{(13)}\sqcup E_{3w}^{(23)}$ ($a$ each). Define $\ell_w\in(\mathbb{C}^{q^{m(k-1)}})^*$ on basis tuples by forcing slot-wise equality between $E_{1w}^{(12)}$ and $E_{2w}^{(12)}$, between $E_{2w}^{(23)}$ and $E_{3w}^{(23)}$, and between $E_{1w}^{(13)}$ and $E_{3w}^{(13)}$, while fixing every remaining incident edge slot of $w$ (leftover $\{1,w\},\{2,w\},\{3,w\}$ slots and all $\{w,w'\}$ slots for $w'\ge 4$) to index $1\in[q]$. On each terminal $u\in\{1,2,3\}$, define the coordinate projection $\pi_u$ by fixing all leftover $\{u,w\}$ slots not paired in $E_{uw}^{(\bullet)}$ to index $1\in[q]$ and keeping the $m+(k-3)a=L$ active wire slots to each of the other two terminals. For every target assignment on the $3L$ active wires of $K_3$, fixing all leftover $\{u,w\}$ and $\{w,w'\}$ slots (including the unpaired slot when $m$ is odd) to $1\in[q]$ leaves a \emph{unique} surviving preimage across $w\in\{4,\dots,k\}$, contracting each paired $E_{u,w}^{(q)}\boxtimes E_{v,w}^{(q)}$ to $\sum_{i,j=1}^q \delta_{i,j}\,e_i^{(u)}\otimes e_j^{(v)} = E_{u,v}^{(q)}$ and every pinned wire to scalar $1$, hence producing $\mathsf{GT}_q(L\cdot K_3)=\mathsf{GT}_{q^L}(K_3)$. In \eqref{eq:poly_def}, $\pi_1,\pi_2,\pi_3$ set unused terminal variables to $0$ and rename active variables, while $\ell_4,\dots,\ell_k$ substitute $\{0,1\}$ constants for variable blocks $X_4,\dots,X_k$, adding zero gates and proving \eqref{eq:three_term_circuit}.
\end{proof}

Combining \cref{lem:coord_proj,lem:book_triang,lem:yates,lem:three_term} with \cref{assump:spectral}(3) now yields our main theorem across all $k\ge 3$ and all sufficiently large multiplicities $m$.

\begin{theorem}\label{thm:handlebody_main}
Let $\mathcal{C}$ be any modular tensor category of rank $q=|\mathcal{I}|\ge 2$ (for TVBW state sums on a nondegenerate spherical fusion category $\mathcal{A}$, set $\mathcal{C}=\mathcal{Z}(\mathcal{A})$ with $q\ge 4$). Under \cref{assump:spectral}, for $k\ge 3$ set $s_k=\lceil k/3\rceil$, $\gamma(k)=\sqrt{k s_k(k-s_k)/2}$, and
\begin{equation}\label{eq:etak_def}
\eta_k \;:=\; \max\!\left(\gamma(k),\; \frac{9}{8}(k-1)\right) \;>\; k - 1,
\end{equation}
and equip $M_{K_k}$ and $M_{m\cdot K_k}$ (boundary genus $g=m(k-1)$, triangulable with $\Theta(kg)$ tetrahedra by \cref{lem:book_triang}) with the explicit dual comb basis $\bigotimes_{v=1}^k\mathcal{B}_v^*$ of \cref{lem:coord_proj}:
\begin{enumerate}
\item For every odd $k\ge 3$, the vacuum-neck coordinate restriction $\Pi Z_{\mathcal{C}}(M_{K_k})\preceq_{\mathrm{coord}} Z_{\mathcal{C}}(M_{K_k})$ has maximum bipartite flattening rank $q^{\operatorname{MaxCut}(K_k)}=q^{(k^2-1)/4}$ and asymptotic rank $q^{k^2/4}$, and the full cobordism tensor inherits the lower bound
\begin{equation}\label{eq:rank_maxcut_gap}
\widetilde{\operatorname{R}}_{\mathbb{C}}\bigl(Z_{\mathcal{C}}(M_{K_k})\bigr) \ge \widetilde{\operatorname{R}}_{\mathbb{C}}\bigl(\Pi Z_{\mathcal{C}}(M_{K_k})\bigr) = q^{k^2/4} = q^{\operatorname{MaxCut}(K_k)+1/4} > \max_{A}\operatorname{rank}\bigl(\operatorname{Flat}_A(\Pi Z_{\mathcal{C}}(M_{K_k}))\bigr).
\end{equation}
Here $\max_A$ ranges over all proper cuts $\varnothing\subsetneq A\subsetneq [k]$; when $\mathcal{C}$ is pointed, $\Pi Z_{\mathcal{C}}(M_{K_k})=Z_{\mathcal{C}}(M_{K_k})$, so \eqref{eq:rank_maxcut_gap} holds directly against every bipartite flattening rank of $Z_{\mathcal{C}}(M_{K_k})$ itself.
\item For every fixed $k\ge 3$, fixed $q\ge 2$, and any $\varepsilon > 0$, for \emph{all sufficiently large integers $m\ge 1$} the single connected $3$-manifold $M_{m\cdot K_k}$ ($\varepsilon'=\varepsilon/(k-1)$) satisfies
\begin{equation}\label{eq:single_manifold_lb}
\operatorname{C}_{\mathbb{C}}\!\Bigl(Z_{\mathcal{C}}\bigl(M_{m\cdot K_k}\bigr)\Bigr) \;\ge\; q^{m(\eta_k - \varepsilon)} \;=\; q^{\left(\frac{\eta_k}{k-1} - \varepsilon'\right)g}, \qquad \frac{\eta_k}{k-1} \;\ge\; \max\!\left(\frac{9}{8},\; \frac{k^{3/2}}{3(k-1)}\right) \;>\; 1.
\end{equation}
In particular, $\widetilde{\operatorname{C}}_{\mathbb{C}}(Z_{\mathcal{C}}(M_{K_k}))\ge q^{\eta_k}\ge q^{\max(\frac{9}{8}(k-1),\,\frac{1}{3}k^{3/2})}$ for all $k\ge 3$.
\end{enumerate}
\end{theorem}

\begin{proof}
In $G=m\cdot K_k$, each vertex $v\in[k]$ has degree $L_v=m(k-1)=g$ and $|E|=m\binom{k}{2}$. Pick one edge $e_0\in E$, and for every edge $e=\{u,v\}\in E$ with $u<v$, set
\begin{equation}\label{eq:local_mv_def}
A_{u,e} \;:=\; \begin{cases} S_{00}^{|E|-1} S^{-1} & (e=e_0),\\ S^{-1} & (e\neq e_0), \end{cases} \qquad A_{v,e} \;:=\; I_q, \qquad M_v \;:=\; \bigotimes_{e\ni v} A_{v,e}.
\end{equation}
Since $(S^{-1}\otimes I_q)\bigl(\sum_{i,j\in\mathcal{I}} S_{i,j}\, e_i\otimes e_j\bigr) = \sum_{j\in\mathcal{I}} e_j\otimes e_j = E_{u,v}^{(q)}$, applying $\bigotimes_{v=1}^k M_v$ from \eqref{eq:local_mv_def} to \eqref{eq:hopf_prod} yields the invertible local equivalence
\begin{equation}\label{eq:iso_gt_power}
\Bigl(\bigotimes_{v=1}^k M_v\Bigr) \Pi Z_{\mathcal{C}}\bigl(M_{m\cdot K_k}\bigr) \;=\; \mathsf{GT}_q(m\cdot K_k) \;=\; \bigl(\mathsf{GT}_q(K_k)\bigr)^{\boxtimes m}.
\end{equation}

(1) Set $m=1$ and let $k\ge 3$ be odd. Invertible local maps preserve flattening ranks and asymptotic rank, so \eqref{eq:iso_gt_power} gives $\max_{\varnothing\subsetneq A\subsetneq[k]}\operatorname{rank}(\operatorname{Flat}_A(\Pi Z_{\mathcal{C}}(M_{K_k}))) = q^{\operatorname{MaxCut}(K_k)} = q^{(k^2-1)/4}$ and $\widetilde{\operatorname{R}}_{\mathbb{C}}(\Pi Z_{\mathcal{C}}(M_{K_k})) = \widetilde{\operatorname{R}}_{\mathbb{C}}(\mathsf{GT}_q(K_k)) = q^{k^2/4}$ by \cref{assump:spectral}(3). Monotonicity under $\Pi Z_{\mathcal{C}}(M_{K_k})\preceq_{\mathrm{coord}} Z_{\mathcal{C}}(M_{K_k})$ gives \eqref{eq:rank_maxcut_gap}, and \cref{lem:coord_proj}(2) gives $\Pi Z=Z$ when $\mathcal{C}$ is pointed.

(2) Since $s_k=\lceil k/3\rceil\in[k/3,2k/3]$ and $x(k-x)$ is concave, $s_k(k-s_k)\ge \frac{2}{9}k^2$ (with equality if and only if $3\mid k$), so $\gamma(k)=\sqrt{k s_k(k-s_k)/2}\ge\frac{1}{3}k^{3/2}$ and $\frac{\eta_k}{k-1}\ge\max\bigl(\frac{9}{8},\frac{k^{3/2}}{3(k-1)}\bigr)>1$ for all $k\ge 3$. By \cref{lem:three_term} \eqref{eq:three_term_circuit} and \eqref{eq:zhou_k3_finite} with $L=m+(k-3)\lfloor m/2\rfloor \ge \frac{k-1}{2}m - \frac{k-3}{2}$, we have $\log_q(\operatorname{C}_{\mathbb{C}}(\mathsf{GT}_q(m\cdot K_k))+1) \ge \frac{9(k-1)}{8}m - O_k(1)$ for all $m\ge 1$. Taking the maximum with \eqref{eq:zhou_kk_finite} gives
\begin{equation}\label{eq:gt_combined_lb}
\operatorname{C}_{\mathbb{C}}\!\bigl(\mathsf{GT}_q(m\cdot K_k)\bigr) \;\ge\; q^{m\,\eta_k \,-\, C_{k,q}(\sqrt{m}+1)} - 1 \qquad (\forall\, m\ge 1)
\end{equation}
for a constant $C_{k,q}>0$ independent of $m$. Because $\Pi Z_{\mathcal{C}}(M_{m\cdot K_k})\preceq_{\mathrm{coord}} Z_{\mathcal{C}}(M_{m\cdot K_k})$ adds zero gates, applying \cref{lem:yates} \eqref{eq:yates_bound} to \eqref{eq:iso_gt_power} ($L_v=g=m(k-1)$ across all $k$ legs) and substituting \eqref{eq:gt_combined_lb} yields, for all $m\ge 1$,
\begin{equation}\label{eq:yates_subtract}
\operatorname{C}_{\mathbb{C}}\!\bigl(Z_{\mathcal{C}}(M_{m\cdot K_k})\bigr) \;\ge\; \operatorname{C}_{\mathbb{C}}\!\bigl(\Pi Z_{\mathcal{C}}(M_{m\cdot K_k})\bigr) \;\ge\; q^{m\,\eta_k - C_{k,q}(\sqrt{m}+1)} - 1 - k g(2q-1)q^{m(k-1)}.
\end{equation}
Set $\Delta_k:=\eta_k-(k-1)>0$ and let $0<\varepsilon<\Delta_k$. Dividing the right-hand side of \eqref{eq:yates_subtract} by $q^{m(\eta_k-\varepsilon)}$ gives $q^{m\varepsilon - C_{k,q}(\sqrt{m}+1)} - q^{-m(\eta_k-\varepsilon)} - km(k-1)(2q-1)q^{-m(\Delta_k-\varepsilon)}$, which tends to $+\infty$ as $m\to\infty$ and therefore exceeds $1$ for all sufficiently large $m$ (extending immediately to any $\varepsilon\ge\Delta_k$ by monotonicity of $q^{m(\eta_k-\varepsilon)}$). Likewise, applying the $m$-fold Kronecker power of the single-copy map \eqref{eq:local_mv_def} to $(\Pi Z_{\mathcal{C}}(M_{K_k}))^{\boxtimes m}\preceq_{\mathrm{coord}} Z_{\mathcal{C}}(M_{K_k})^{\boxtimes m}$ via \cref{lem:yates} ($L_v=m(k-1)$, subtracting the same $km(k-1)(2q-1)q^{m(k-1)}$ overhead without identifying $Z_{\mathcal{C}}(M_{m\cdot K_k})$ and $Z_{\mathcal{C}}(M_{K_k})^{\boxtimes m}$) and taking $m$-th roots gives $\widetilde{\operatorname{C}}_{\mathbb{C}}(Z_{\mathcal{C}}(M_{K_k}))\ge q^{\eta_k}$, proving \eqref{eq:single_manifold_lb}.
\end{proof}

Because cut-respecting formal dynamic programming on a closed $3$-manifold $W = M_{m\cdot K_k}\cup_\varphi M'$ constructs the half-manifold polynomial $f_{Z_{\mathcal{C}}(M_{m\cdot K_k})}$ before pairing across $\partial M_{m\cdot K_k}$, \cref{thm:handlebody_main}(2) yields the following corollary for every $k\ge 3$ and all sufficiently large $m$.

\begin{corollary}\label{cor:closed_dp}
Fix $k\ge 3$ and the explicit dual comb basis $\bigotimes_{v=1}^k\mathcal{B}_v^*$ of \cref{lem:coord_proj}, and let $W = M_{m\cdot K_k} \cup_{\varphi} M'$ be any closed oriented $3$-manifold glued along $\Sigma=\partial M_{m\cdot K_k}$ ($g=m(k-1)$). For every $0<\varepsilon<\eta_k-(k-1)$ and all sufficiently large $m\ge 1$, any cut-respecting algorithm that constructs a division-free arithmetic circuit computing the formal half-manifold polynomial $f_{Z_{\mathcal{C}}(M_{m\cdot K_k})}$ prior to gluing with $M'$ requires at least $q^{m(\eta_k-\varepsilon)}$ gates, strictly exceeding the retained single-boundary dimension $Q=q^{m(k-1)}$ (which equals $h_g:=\dim\mathcal{H}_{\mathcal{C}}(\Sigma_v)=\sum_{i\in\mathcal{I}}S_{0i}^{2-2g}$ when $\mathcal{C}$ is pointed). Moreover, for any unitary $\mathcal{C}$ write $b:=\log_q(D_{\mathcal{C}}^2)$, so $(D_{\mathcal{C}}^2)^{g-1}\le h_g\le q(D_{\mathcal{C}}^2)^{g-1}$; whenever $\frac{\eta_k}{k-1}>b$, choosing $0<\varepsilon<\eta_k-(k-1)b$ ensures $q^{m(\eta_k-\varepsilon)}>h_g$ for all sufficiently large $m$ (for $\mathrm{RT\text{-}Fib}$ and $\mathrm{TV\text{-}Fib}$, $b=\log_2(D_{\mathrm{Fib}}^2)\approx 1.8552$, which holds for every $k\ge 28$ since $\frac{\eta_{28}}{27}=\frac{\sqrt{2520}}{27}\approx 1.8592>b$ and $\frac{\eta_k}{k-1}\ge\frac{k^{3/2}}{3(k-1)}\ge\frac{29^{3/2}}{84}\approx 1.8592>b$ for all $k\ge 29$). Algorithms that only tabulate raw coefficients or contract $Z_{\mathcal{C}}(M_{m\cdot K_k})$ against a specific state $Z_{\mathcal{C}}(\overline{M}')$ (which need not be a product state) without building $f_{Z_{\mathcal{C}}(M_{m\cdot K_k})}$ formally are outside this formal-circuit model; see \cref{sec:open}.
\end{corollary}

\subsection{Non-Pointed Boundary Sectors}

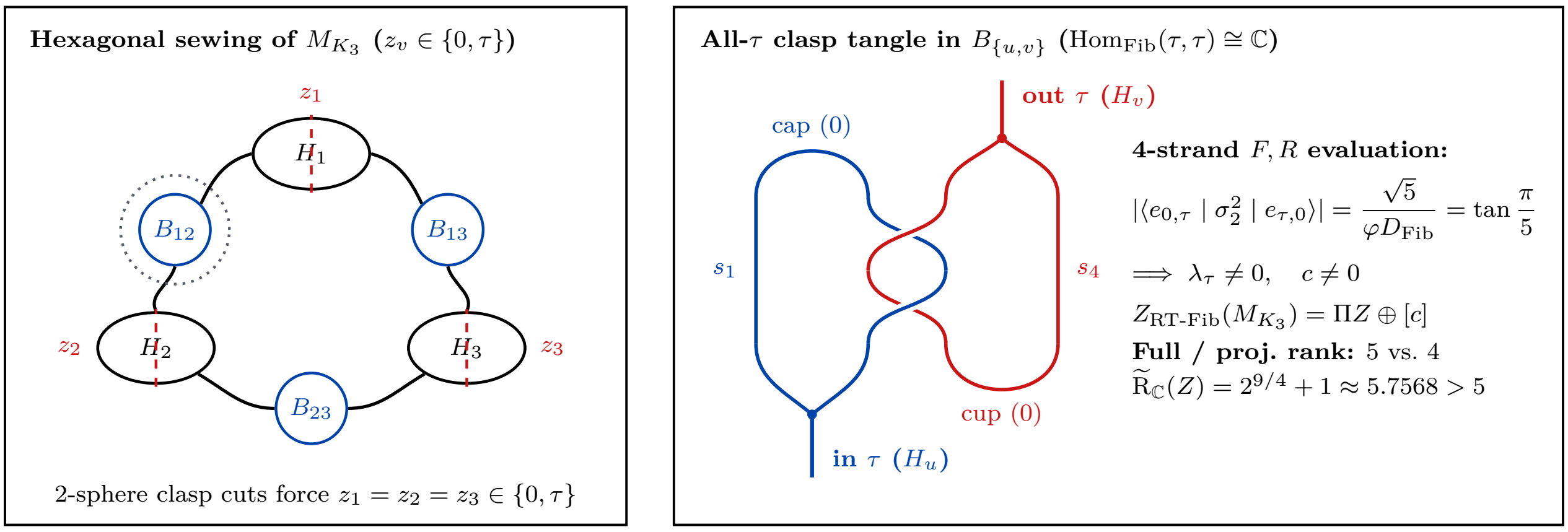
\begin{figure}[!htbp]
\centering
\resizebox{0.98\linewidth}{!}{%
\begin{tikzpicture}[
  hub/.style={ellipse, draw=black, fill=white, line width=0.95pt, minimum width=13.5mm, minimum height=8.2mm, inner sep=1pt, font=\scriptsize\bfseries},
  clasp/.style={circle, draw=rootblue, fill=white, line width=0.9pt, minimum size=8.2mm, inner sep=0.5pt, font=\scriptsize\bfseries, text=rootblue}
]
  \begin{scope}[shift={(0,0)}]
    \draw[black, line width=0.8pt] (-3.55,-3.00) rectangle (3.65,3.00);
    \node[font=\scriptsize\bfseries, anchor=north west] at (-3.40, 2.88) {Hexagonal sewing of $M_{K_3}$ ($z_v\in\{0,\tau\}$)};

    \node[hub] (h1) at ( 0.00, 1.30) {$H_1$};
    \node[hub] (h2) at (-1.80,-0.95) {$H_2$};
    \node[hub] (h3) at ( 1.80,-0.95) {$H_3$};

    \node[clasp] (b12) at (-1.58, 0.42) {$B_{12}$};
    \node[clasp] (b23) at ( 0.00,-1.65) {$B_{23}$};
    \node[clasp] (b13) at ( 1.58, 0.42) {$B_{13}$};

    \draw[black, line width=1.05pt] (h1.west) to[out=195,in=65] (b12.north east);
    \draw[black, line width=1.05pt] (b12.south) to[out=-105,in=115] (h2.north);
    \draw[black, line width=1.05pt] (h2.south east) to[out=-30,in=180] (b23.west);
    \draw[black, line width=1.05pt] (b23.east) to[out=0,in=-150] (h3.south west);
    \draw[black, line width=1.05pt] (h3.north) to[out=65,in=-75] (b13.south);
    \draw[black, line width=1.05pt] (b13.north west) to[out=115,in=-15] (h1.east);

    \draw[rootred, dashed, line width=0.9pt] (0.00, 0.85) -- (0.00, 1.75);
    \node[font=\scriptsize\bfseries, color=rootred, anchor=south] at (0.00, 1.77) {$z_1$};
    \draw[rootred, dashed, line width=0.9pt] (-1.80,-1.40) -- (-1.80,-0.50);
    \node[font=\scriptsize\bfseries, color=rootred, anchor=east] at (-2.52,-0.95) {$z_2$};
    \draw[rootred, dashed, line width=0.9pt] ( 1.80,-1.40) -- ( 1.80,-0.50);
    \node[font=\scriptsize\bfseries, color=rootred, anchor=west] at ( 2.52,-0.95) {$z_3$};

    \draw[rootgray, dotted, line width=0.9pt] (-1.58, 0.42) circle (0.63cm);
    \node[font=\scriptsize, color=black] at (0.05,-2.66) {2-sphere clasp cuts force $z_1=z_2=z_3\in\{0,\tau\}$};
  \end{scope}

  \begin{scope}[shift={(9.05,0)}]
    \draw[black, line width=0.8pt] (-4.85,-3.00) rectangle (5.45,3.00);
    \node[font=\scriptsize\bfseries, anchor=north west] at (-4.68, 2.88) {All-$\tau$ clasp tangle in $B_{\{u,v\}}$ ($\operatorname{Hom}_{\mathrm{Fib}}(\tau,\tau)\cong\mathbb{C}$)};

    \draw[rootblue, line width=1.3pt] (-3.25,-2.45) -- (-3.25,-1.72);
    \node[font=\scriptsize\bfseries, color=rootblue, anchor=west] at (-3.15,-2.25) {in $\tau$ ($H_u$)};
    \fill[rootblue] (-3.25,-1.72) circle (1.6pt);
    \draw[rootblue, line width=1.15pt] (-3.25,-1.72) to[out=140,in=-90] (-3.90,-0.90);
    \draw[rootblue, line width=1.15pt] (-3.25,-1.72) to[out=40,in=-90]  (-2.60,-0.90);

    \draw[rootred, line width=1.15pt] (-1.70,-0.90) to[out=-90,in=-90,looseness=1.40] (-0.40,-0.90);
    \node[font=\scriptsize, color=rootred] at (-1.05,-1.72) {cup ($0$)};

    \draw[rootblue, line width=1.15pt] (-3.90,-0.90) -- (-3.90, 0.80);
    \draw[rootred, line width=1.15pt]  (-0.40,-0.90) -- (-0.40, 0.80);
    \node[font=\scriptsize, color=rootblue, anchor=east] at (-3.98,-0.05) {$s_1$};
    \node[font=\scriptsize, color=rootred, anchor=west]  at (-0.32,-0.05) {$s_4$};

    \draw[rootred, line width=1.15pt]  (-1.70,-0.90) to[out=90,in=-90] (-2.60,-0.05);
    \draw[white, line width=3.8pt]     (-2.60,-0.90) to[out=90,in=-90] (-1.70,-0.05);
    \draw[rootblue, line width=1.15pt] (-2.60,-0.90) to[out=90,in=-90] (-1.70,-0.05);

    \draw[rootblue, line width=1.15pt] (-1.70,-0.05) to[out=90,in=-90] (-2.60, 0.80);
    \draw[white, line width=3.8pt]     (-2.60,-0.05) to[out=90,in=-90] (-1.70, 0.80);
    \draw[rootred, line width=1.15pt]  (-2.60,-0.05) to[out=90,in=-90] (-1.70, 0.80);

    \draw[rootblue, line width=1.15pt] (-3.90, 0.80) to[out=90,in=90,looseness=1.40] (-2.60, 0.80);
    \node[font=\scriptsize, color=rootblue] at (-3.25, 1.62) {cap ($0$)};

    \draw[rootred, line width=1.15pt] (-1.70, 0.80) to[out=90,in=-140] (-1.05, 1.48);
    \draw[rootred, line width=1.15pt] (-0.40, 0.80) to[out=90,in=-40]  (-1.05, 1.48);
    \fill[rootred] (-1.05, 1.48) circle (1.6pt);
    \draw[rootred, line width=1.3pt] (-1.05, 1.48) -- (-1.05, 2.15);
    \node[font=\scriptsize\bfseries, color=rootred, anchor=west] at (-0.95, 1.96) {out $\tau$ ($H_v$)};

    \node[align=left, font=\scriptsize, anchor=west] at (0.32, -0.05) {
      \textbf{4-strand $F,R$ evaluation:}\\[4pt]
      $|\langle e_{0,\tau}\mid\sigma_2^2\mid e_{\tau,0}\rangle| = \dfrac{\sqrt{5}}{\varphi D_{\mathrm{Fib}}} = \tan\dfrac{\pi}{5}$\\[7pt]
      $\Longrightarrow\; \lambda_\tau \neq 0,\quad c \neq 0$\\[4pt]
      $Z_{\mathrm{RT\text{-}Fib}}(M_{K_3}) = \Pi Z \oplus [c]$\\[3pt]
      \textbf{Full / proj.\ rank:} $5$ vs.\ $4$\\
      $\widetilde{\operatorname{R}}_{\mathbb{C}}(Z) = 2^{9/4}+1 \approx 5.7568 > 5$
    };
  \end{scope}
\end{tikzpicture}%
}
\caption{Non-vacuum waist sector on cyclic hexagonal $M_{K_3}$ (\cref{prop:hex_fib}): left, cutting each genus-$2$ handlebody $H_v$ into $\mathbb{C}^4\oplus\mathbb{C}^1$ along waist $\gamma_v$ ($z_v\in\{0,\tau\}$) and surrounding each clasp by a $2$-punctured sphere forces $z_1=z_2=z_3$; right, $4$-strand presentation of the two $+1$-linked $\tau$-tadpoles inside $B_{\{u,v\}}$, whose nonzero matrix element produces the extra rank-$1$ block $[c]$.}
\label{fig:hex_fib_tangle}
\end{figure}

In \eqref{eq:rank_maxcut_gap}, the bipartite rank cap $q^{(k^2-1)/4}$ bounds the vacuum-neck projection $\Pi Z_{\mathcal{C}}(M_{K_k})$. For non-pointed categories ($\mathcal{B}_v^{\mathrm{nonvac}}\neq\varnothing$ at genus $g\ge 2$), the full cobordism tensor $Z_{\mathcal{C}}(M_{K_k})$ can carry additional rank from non-vacuum waist sectors. The next proposition evaluates this exact non-vacuum block on hexagonal $M_{K_3}$ (\cref{fig:hex_fib_tangle}) in Fibonacci TQFT using punctured $S$-matrices~\cite{BDG19}.

\begin{proposition}\label{prop:hex_fib}
Realize $M_{K_3}=S^3\setminus\mathrm{int}(H_1\sqcup H_2\sqcup H_3)$ by alternating three genus-$2$ hubs and three $+1$-Hopf clasp balls along an unknotted planar hexagon with untwisted $1$-handles (\cref{fig:hex_fib_tangle}, left). In $\mathrm{RT\text{-}Fib}$ ($\mathcal{I}=\{0,\tau\}$, $\tau\otimes\tau=0\oplus\tau$, $d_\tau=\varphi=\frac{1+\sqrt{5}}{2}$, $D_{\mathrm{Fib}}=\sqrt{1+\varphi^2}$), cutting each boundary surface $\Sigma_2=\partial H_v$ along its separating waist circle $\gamma_v$ (and $H_v$ along its spanning waist disk) decomposes $\mathcal{H}_{\mathrm{RT\text{-}Fib}}(\Sigma_2)\cong\mathbb{C}^4\oplus\mathbb{C}^1$, in which:
\begin{enumerate}
\item The full cobordism tensor splits into the direct sum
\begin{equation}\label{eq:hex_fib_decomp}
Z_{\mathrm{RT\text{-}Fib}}(M_{K_3}) \;=\; \Pi Z_{\mathrm{RT\text{-}Fib}}(M_{K_3}) \;\oplus\; [c], \qquad c \neq 0,
\end{equation}
of single-boundary flattening rank $4+1=5$ (versus $4$ for $\Pi Z$), while in $\mathrm{TV\text{-}Fib}=\mathcal{Z}(\mathrm{Fib})$ doubling yields four direct-sum blocks of single-boundary ranks $16,4,4,1$ totaling $25$ (versus $16$ for $\Pi Z_{\mathrm{TV\text{-}Fib}}$).
\item Under \cref{assump:spectral}(3), the full non-pointed cobordism tensors on this planar hexagonal $M_{K_3}$ have exact asymptotic ranks and asymptotic circuit sizes strictly exceeding their full bipartite cut ranks $5$ and $25$:
\begin{equation}\label{eq:hex_fib_asymp}
\begin{aligned}
\widetilde{\operatorname{R}}_{\mathbb{C}}\!\bigl(Z_{\mathrm{RT\text{-}Fib}}(M_{K_3})\bigr) &\;=\; \widetilde{\operatorname{C}}_{\mathbb{C}}\!\bigl(Z_{\mathrm{RT\text{-}Fib}}(M_{K_3})\bigr) \;=\; 2^{9/4}+1 \;\approx\; 5.7568 \;>\; 5,\\
\widetilde{\operatorname{R}}_{\mathbb{C}}\!\bigl(Z_{\mathrm{TV\text{-}Fib}}(M_{K_3})\bigr) &\;=\; \widetilde{\operatorname{C}}_{\mathbb{C}}\!\bigl(Z_{\mathrm{TV\text{-}Fib}}(M_{K_3})\bigr) \;=\; \bigl(2^{9/4}+1\bigr)^2 \;\approx\; 33.1411 \;>\; 25.
\end{aligned}
\end{equation}
\end{enumerate}
\end{proposition}

\begin{proof}
(1) Cutting $\Sigma_2=\partial H_v$ along $\gamma_v$ and $H_v$ along its spanning disk splits $H_v$ into two $1$-punctured solid tori sharing waist charge $z_v\in\{0,\tau\}$. Since $\dim\mathcal{H}(T^2_0;0)=2$ and $\dim\mathcal{H}(T^2_0;\tau)=N_{\tau\tau}^\tau=1$, $\mathcal{H}_{\mathrm{RT\text{-}Fib}}(\Sigma_2)\cong\mathbb{C}^4\oplus\mathbb{C}^1$, where $\mathbb{C}^4$ is the vacuum-neck span of \cref{lem:coord_proj} and $\mathbb{C}^1$ is spanned by two $\tau$-loops joined across the waist disk by a $\tau$-arc. Surrounding each clasp ball $B_{\{u,v\}}$ by a $2$-sphere pierced by $(z_u,z_v)$ forces $z_u=z_v$ since $\dim\operatorname{Hom}_{\mathrm{Fib}}(z_u,z_v)=\delta_{z_u,z_v}$, leaving only $(0,0,0)$ ($\Pi Z$) and $(\tau,\tau,\tau)$ ($[c]$).

In the $(\tau,\tau,\tau)$ sector, two $+1$-linked $0$-framed $\tau$-tadpoles meet inside $B_{\{u,v\}}$ (\cref{fig:hex_fib_tangle}, right, matching on closure the punctured $S$-matrix $S^{(\tau)}$~\cite{BDG19}). In unitary $\mathrm{RT\text{-}Fib}$ ($\hat{c}=14/5$, $\theta_0=1$, $\theta_\tau=e^{4\pi i/5}$), $\tau=\tau^*$ is unoriented with Frobenius--Schur indicator $+1$, and ribbon balancing $\theta_c=\theta_\tau^2(R^{\tau\tau}_c)^2$ fixes $(R^{\tau\tau}_0)^2=e^{-8\pi i/5}$ and $(R^{\tau\tau}_\tau)^2=e^{6\pi i/5}$. Fix orthonormal trivalent vertices $(v_{\tau,\tau}^\tau)^\dagger\circ v_{\tau,\tau}^\tau=\mathrm{id}_\tau$ and rigid vacuum cup/cap $|\mathrm{cup}_\tau\rangle=\sqrt{\varphi}\,|0\rangle$, $\langle\mathrm{cap}_\tau|=\sqrt{\varphi}\,\langle 0|$ ($\langle\mathrm{cap}_\tau\mid\mathrm{cup}_\tau\rangle=\varphi$, snake straightening $=\mathrm{id}_\tau$). In \cref{fig:hex_fib_tangle} (right), each $0$-framed loop has zero self-writhe and links the other via $\sigma_{23}^2=(R^{\tau\tau}_\tau)^2\,\mathrm{id}_{\tau\otimes\tau}+\bigl((R^{\tau\tau}_0)^2-(R^{\tau\tau}_\tau)^2\bigr)P_0$, where $E_{23}:=|\mathrm{cup}_{23}\rangle\langle\mathrm{cap}_{23}|$ and $P_0:=\varphi^{-1}E_{23}$ is the normalized vacuum projector. Diagrammatically, $\mathrm{id}_{\tau\otimes\tau}$ leaves two unlinked tadpoles that vanish by $\operatorname{Hom}_{\mathrm{Fib}}(\tau,\mathbf{1})=0$; with the raw external cup and cap, the unnormalized diagram $E_{23}=|\mathrm{cup}_{23}\rangle\langle\mathrm{cap}_{23}|$ straightens by two snake identities to $(v_{\tau,\tau}^\tau)^\dagger\circ v_{\tau,\tau}^\tau=\mathrm{id}_\tau$, so the normalized vacuum projector $P_0=\varphi^{-1}E_{23}$ contributes $\varphi^{-1}\,\mathrm{id}_\tau$ to this contraction, giving the exact raw clasp scalar $\lambda_\tau^{\mathrm{raw}}=\varphi^{-1}(e^{-8\pi i/5}-e^{6\pi i/5})$ (with $|\lambda_\tau^{\mathrm{raw}}|^2=3-\varphi$). Equivalently, in the $4$-strand space $\operatorname{Hom}_{\mathrm{Fib}}(\tau,(\tau\otimes\tau)_a\otimes(\tau\otimes\tau)_b)$ with orthonormal basis $\{e_{0,\tau},e_{\tau,0},e_{\tau,\tau}\}$, $|\mathrm{in}\rangle=\sqrt{\varphi}\,|e_{\tau,0}\rangle$, $\langle\mathrm{out}|=\sqrt{\varphi}\,\langle e_{0,\tau}|$, and two unitary $F$-moves $F^{\tau\tau\tau}_\tau=\bigl(\begin{smallmatrix}\varphi^{-1}&\varphi^{-1/2}\\\varphi^{-1/2}&-\varphi^{-1}\end{smallmatrix}\bigr)$ map $(1(23)_0 4)$ to the unit vector $v=(\varphi^{-1},\varphi^{-1},-\varphi^{-3/2})^{\mathsf{T}}$, so $\sigma_2^2=(R^{\tau\tau}_\tau)^2 I_3+\bigl((R^{\tau\tau}_0)^2-(R^{\tau\tau}_\tau)^2\bigr)vv^\dagger$ gives $\lambda_\tau^{\mathrm{raw}}=\varphi\langle e_{0,\tau}\mid\sigma_2^2\mid e_{\tau,0}\rangle$ with
\begin{equation}\label{eq:clasp_tau_val}
\begin{aligned}
\langle e_{0,\tau}\mid\sigma_2^2\mid e_{\tau,0}\rangle &\;=\; v_1\overline{v_2}\bigl(e^{-8\pi i/5} - e^{6\pi i/5}\bigr) \;=\; \varphi^{-2}\bigl(e^{-8\pi i/5} - e^{6\pi i/5}\bigr),\\
\bigl|\langle e_{0,\tau}\mid\sigma_2^2\mid e_{\tau,0}\rangle\bigr|^2 &\;=\; 5 - 2\sqrt{5} \;=\; \tan^2\frac{\pi}{5} \;\neq\; 0.
\end{aligned}
\end{equation}
Thus each clasp acts as $\lambda_\tau\,\mathrm{id}_\tau$ with $\lambda_\tau\neq 0$ (rescaled from $\lambda_\tau^{\mathrm{raw}}$ only by nonzero gluing factors of $D_{\mathrm{Fib}}$); closing the three hub arcs forms one unknotted $\tau$-circle of RT value $\varphi/D_{\mathrm{Fib}}\neq 0$, yielding $c\neq 0$ and cut rank $4+1=5$. In $\mathrm{TV\text{-}Fib}\cong\mathrm{RT\text{-}Fib}\boxtimes\overline{\mathrm{RT\text{-}Fib}}$, expanding $(\Pi Z\oplus[c])\boxtimes(\overline{\Pi Z}\oplus[\overline{c}])$ yields four direct-sum blocks of single-leg ranks $16,4,4,1$ summing to $25$.

(2) Over $\mathbb{C}$, the invertible block-diagonal local maps $\operatorname{diag}(M_v,c^{-1/3})$ ($v=1,2,3$) carry $\Pi Z\oplus[c]$ to the real normal form $T_{\mathrm{hex}}:=\mathsf{GT}_2(K_3)\oplus[1]$, and hence carry $Z_{\mathrm{TV\text{-}Fib}}(M_{K_3})=Z_{\mathrm{RT\text{-}Fib}}(M_{K_3})\boxtimes\overline{Z_{\mathrm{RT\text{-}Fib}}(M_{K_3})}$ to $T_{\mathrm{hex}}\boxtimes\overline{T_{\mathrm{hex}}} = T_{\mathrm{hex}}^{\boxtimes 2}$. By Strassen's spectral duality and \cref{assump:spectral}(3) (\cite{Zhou26}, Thms.~1.8 and 2.15), every $\phi\in\Phi_{3,\mathbb{C}}$ satisfies $\phi(T_{\mathrm{hex}})=\phi(\mathsf{GT}_2(K_3))+1$ and $\phi(T_{\mathrm{hex}}^{\boxtimes 2})=(\phi(\mathsf{GT}_2(K_3))+1)^2$; maximizing over $\Phi_{3,\mathbb{C}}$ gives $\widetilde{\operatorname{R}}_{\mathbb{C}}(T_{\mathrm{hex}})=2^{9/4}+1\approx 5.7568$ and $\widetilde{\operatorname{R}}_{\mathbb{C}}(T_{\mathrm{hex}}^{\boxtimes 2})=(2^{9/4}+1)^2\approx 33.1411$, and conciseness at order $3$ (\cite{Zhou26}, Thm.~2.20) equates $\widetilde{\operatorname{C}}_{\mathbb{C}}=\widetilde{\operatorname{R}}_{\mathbb{C}}$ for both, proving \eqref{eq:hex_fib_asymp}.
\end{proof}

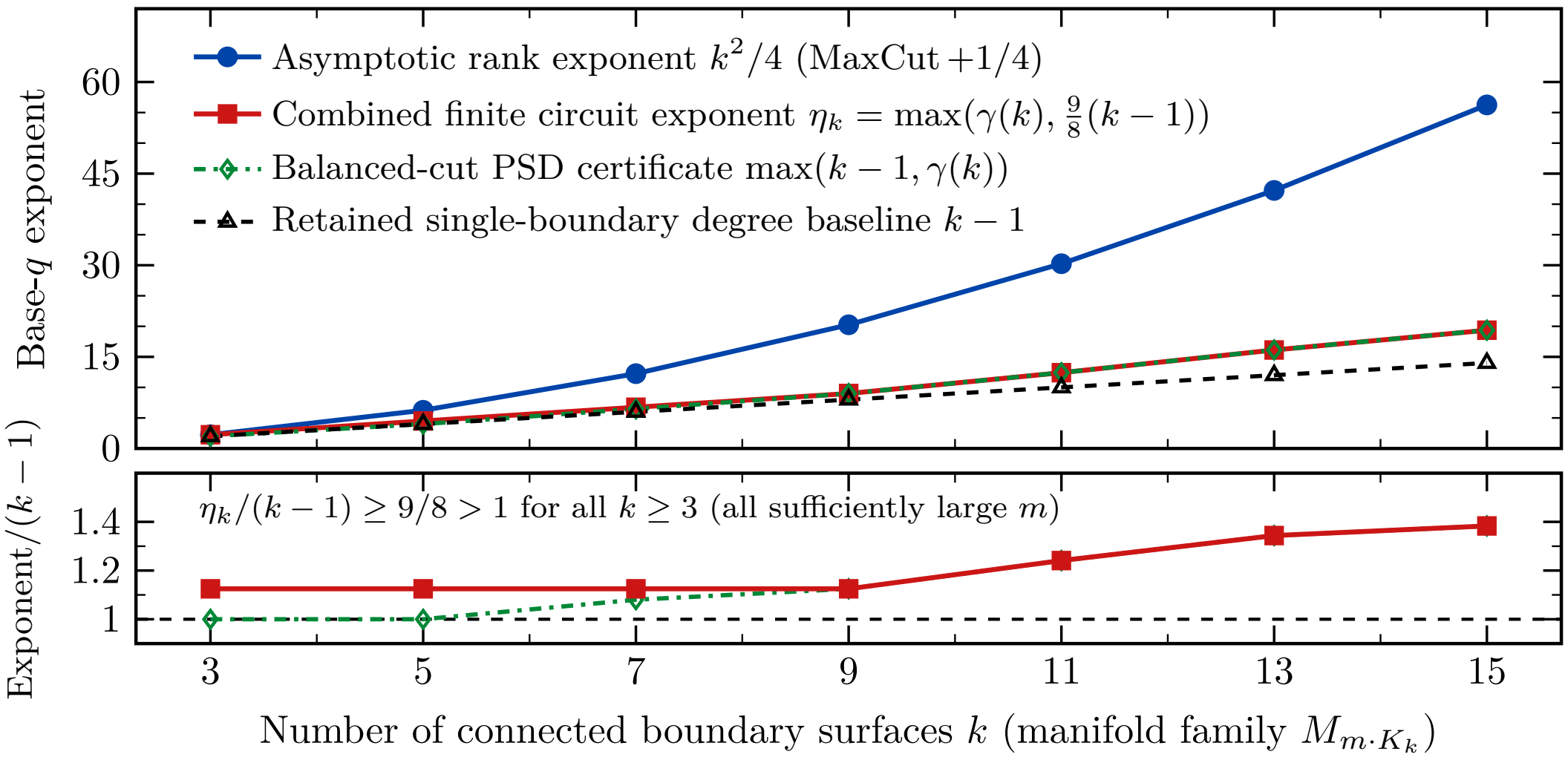
\begin{figure}[!htbp]
\centering
\begin{tikzpicture}
  \begin{axis}[
    name=mainpad,
    width=0.84\linewidth,
    height=5.5cm,
    scale only axis=false,
    xmin=2.3, xmax=15.7,
    ymin=0, ymax=72,
    xtick={3,5,7,9,11,13,15},
    xticklabels=\empty,
    ytick={0,15,30,45,60},
    minor x tick num=1,
    minor y tick num=2,
    axis line style={black, line width=0.85pt},
    tick pos=both,
    tick align=inside,
    major tick length=4.6pt,
    minor tick length=2.4pt,
    major tick style={black, line width=0.65pt},
    minor tick style={black, line width=0.45pt},
    ylabel={Base-$q$ exponent},
    ylabel style={font=\small},
    tick label style={font=\small},
    legend style={
      at={(0.03,0.97)},
      anchor=north west,
      draw=none,
      fill=none,
      font=\footnotesize,
      cells={anchor=west},
      row sep=1.2pt
    }
  ]
    \addplot[color=rootblue, line width=1.25pt, mark=*, mark size=2.0pt] coordinates {
      (3,2.25) (5,6.25) (7,12.25) (9,20.25) (11,30.25) (13,42.25) (15,56.25)
    };
    \addlegendentry{Asymptotic rank exponent $k^2/4$ ($\operatorname{MaxCut}+1/4$)}

    \addplot[color=rootred, line width=1.25pt, mark=square*, mark size=1.85pt] coordinates {
      (3,2.2500) (5,4.5000) (7,6.7500) (9,9.0000) (11,12.4097) (13,16.1245) (15,19.3649)
    };
    \addlegendentry{Combined finite circuit exponent $\eta_k=\max(\gamma(k),\frac{9}{8}(k-1))$}

    \addplot[color=rootgreen, line width=1.1pt, dashdotted, mark=diamond, mark options={solid, line width=0.85pt}, mark size=2.2pt] coordinates {
      (3,2.0000) (5,4.0000) (7,6.4807) (9,9.0000) (11,12.4097) (13,16.1245) (15,19.3649)
    };
    \addlegendentry{Balanced-cut PSD certificate $\max(k-1,\gamma(k))$}

    \addplot[color=black, line width=1.05pt, dashed, mark=triangle, mark options={solid, line width=0.85pt}, mark size=2.2pt] coordinates {
      (3,2) (5,4) (7,6) (9,8) (11,10) (13,12) (15,14)
    };
    \addlegendentry{Retained single-boundary degree baseline $k-1$}
  \end{axis}

  \begin{axis}[
    at={(mainpad.south west)},
    anchor=north west,
    yshift=-2.2mm,
    width=0.84\linewidth,
    height=3.1cm,
    scale only axis=false,
    xmin=2.3, xmax=15.7,
    ymin=0.90, ymax=1.60,
    xtick={3,5,7,9,11,13,15},
    ytick={1.0,1.2,1.4},
    minor x tick num=1,
    minor y tick num=1,
    axis line style={black, line width=0.85pt},
    tick pos=both,
    tick align=inside,
    major tick length=4.6pt,
    minor tick length=2.4pt,
    major tick style={black, line width=0.65pt},
    minor tick style={black, line width=0.45pt},
    xlabel={Number of connected boundary surfaces $k$ (manifold family $M_{m\cdot K_k}$)},
    ylabel={Exponent$/(k-1)$},
    xlabel style={font=\small},
    ylabel style={font=\footnotesize},
    tick label style={font=\small}
  ]
    \addplot[black, dashed, line width=0.8pt, domain=2.3:15.7] {1.0};
    \node[font=\scriptsize, color=black, anchor=west] at (axis cs:2.75,1.45) {$\eta_k/(k-1)\ge 9/8 > 1$ for all $k\ge 3$ (all sufficiently large $m$)};

    \addplot[color=rootgreen, line width=1.1pt, dashdotted, mark=diamond, mark options={solid, line width=0.85pt}, mark size=2.2pt] coordinates {
      (3,1.0000) (5,1.0000) (7,1.0801) (9,1.1250) (11,1.2410) (13,1.3437) (15,1.3832)
    };

    \addplot[color=rootred, line width=1.25pt, mark=square*, mark size=1.85pt] coordinates {
      (3,1.1250) (5,1.1250) (7,1.1250) (9,1.1250) (11,1.2410) (13,1.3437) (15,1.3832)
    };
  \end{axis}
\end{tikzpicture}
\caption{Upper panel: base-$q$ asymptotic rank exponent $k^2/4$, combined finite circuit lower-bound exponent $\eta_k=\max(\gamma(k),\frac{9}{8}(k-1))$ of \cref{thm:handlebody_main}(2), balanced-cut PSD certificate $\max(k-1,\gamma(k))$, and retained degree baseline $k-1$ for odd $k\in[3,15]$. Lower ratio panel: ratio to $k-1$, showing how the three-terminal contraction (\cref{lem:three_term}) lifts $k\in\{3,5,7\}$ to $9/8=1.1250$ before $\gamma(k)/(k-1)$ overtakes $9/8$ for all $k>9$ ($1.2410$ at $k=11$, $1.3832$ at $k=15$).}
\label{fig:exponents}
\end{figure}

The base-$q$ scaling exponents of \cref{thm:handlebody_main} across odd $k\in[3,15]$ are plotted in \cref{fig:exponents}, together with numerical evaluations across unitary, chiral, and non-pointed modular categories in \cref{tab:numerics}.

\begin{table}[!htbp]
\centering
\caption{Numerical verification summary across concrete $3$-manifolds and modular categories (non-integer values are displayed rounded to $4$ decimal places; unrounded formulas agree with direct Python tensor/matrix evaluations to internal residual $<10^{-12}$). Attained bipartite cut ranks are separated from single-boundary Verlinde dimensions $h_g=\sum_i S_{0i}^{2-2g}$ (versus retained $Q=q^g$); for Fibonacci, the exact integer recurrence $u_0=2,u_1=5,u_n=5u_{n-1}-5u_{n-2}$ ($u_n=(\frac{5+\sqrt{5}}{2})^n+(\frac{5-\sqrt{5}}{2})^n$) gives $h_g=u_{g-1}$ in $\mathrm{RT\text{-}Fib}$ and $u_{g-1}^2$ in $\mathrm{TV\text{-}Fib}$ ($u_5^2=390{,}625$ at $g=6$, $u_{11}^2=1{,}933{,}837{,}890{,}625$ at $g=12$).}
\label{tab:numerics}
\small
\begin{tabularx}{\linewidth}{>{\raggedright\arraybackslash}p{0.19\linewidth}>{\raggedright\arraybackslash}p{0.17\linewidth}YYY}
\toprule
\textbf{$3$-Manifold $(M,\partial M)$} & \textbf{Category ($q$, $\hat{c}$)} & \textbf{Cut Rank \& Boundary Dim} & \textbf{Asymptotic Rank / Price} & \textbf{Unconditional Circuit Bound} \\
\midrule
$\Sigma_{0,3}\times S^1$ vs.\ $X_{\mathrm{pair}}$ & $SU(2)_4$ ($q=5$, $\hat{c}=2$) & All $3$ cuts rank $5$ ($h_1=5$) & Planar price $3.4829 > 3.3774$ & Opt.\ copy rate $= 1.0312$ \\
$\Sigma_{0,3}\times S^1$ vs.\ $X_{\mathrm{pair}}$ & $SU(2)_{20}$ ($q=21$, $\hat{c}=\frac{30}{11}$) & All $3$ cuts rank $21$ ($h_1=21$) & Planar price $6.5885 > 5.6994$ & Opt.\ copy rate $= 1.1560$ \\
Hexagonal $M_{K_3}$ ($g=2$) & $\mathrm{RT\text{-}Fib}$ ($q=2$, $\hat{c}=\frac{14}{5}$) & $\Pi Z$ rk $4$; full $Z$ rk $5$ ($Q=4,h_2=5$) & $\Pi Z$: $4.7568$; full $Z$: $5.7568 > 5$ & $\Pi Z$: $4.7568$; full $Z$: $5.7568 > 5$ \\
Hexagonal $M_{K_3}$ ($g=2$) & $\mathrm{TV\text{-}Fib}$ ($q=4$, $\hat{c}=0$) & $\Pi Z$ rk $16$; full $Z$ rk $25$ ($Q=16,h_2=25$) & $\Pi Z$: $22.6274$; full $Z$: $33.1411 > 25$ & $\Pi Z$: $22.6274$; full $Z$: $33.1411 > 25$ \\
$M_{m\cdot K_7}$ ($g=6m$) & $\mathrm{TV\text{-}Fib}$ ($q=4$, $\hat{c}=0$) & $\Pi Z$ cut rk $4^{12m}$ ($Q=4^{6m}$, $h_{6m}=u_{6m-1}^2$) & $\widetilde{\operatorname{R}}_{\mathbb{C}}\ge 4^{12.25m}$ & Large $m$: $\operatorname{C}_{\mathbb{C}}\ge 4^{(6.7500-\varepsilon)m}$ \\
$M_{m\cdot K_{15}}$ ($g=14m$) & $SU(2)_3$ ($q=4$, $\hat{c}=\frac{9}{5}$) & $\Pi Z$ cut rk $4^{56m}$ ($Q=4^{14m}$) & $\widetilde{\operatorname{R}}_{\mathbb{C}}\ge 4^{56.25m}$ & Large $m$: $\operatorname{C}_{\mathbb{C}}\ge 4^{(19.3649-\varepsilon)m}$ \\
\bottomrule
\end{tabularx}
\end{table}

\section{Borromean Exterior and Two-Error Rigidity}\label{sec:hyperbolic_adelic}

The manifolds $M_G$ in \cref{sec:handlebody} rely on pairwise Hopf linking. To show that genuine $3$-body entanglement also arises on hyperbolic link complements with \emph{zero} pairwise linking, we evaluate twisted Dijkgraaf--Witten theory on the Borromean rings exterior $M_{\mathrm{Bor}}=S^3\setminus\nu(L_1\cup L_2\cup L_3)$ ($\partial M_{\mathrm{Bor}}=T^2_1\sqcup T^2_2\sqcup T^2_3$), and then prove two-error wire-length rigidity over number fields via dual-trace projections.

The next theorem evaluates the $8\times 8\times 8$ zero-longitude Borromean cobordism tensor in $(\mathbb{Z}/2)^3$ Type-III twisted Dijkgraaf--Witten theory within the $22$-dimensional Freed--Quinn torus space~\cite{FQ93}.

\begin{theorem}\label{thm:borromean}
Let $A=(\mathbb{Z}/2)^3\cong\mathbb{F}_2^3$, and compare the trivial $3$-cocycle $\omega_0=1$ against the Type-III $3$-cocycle $\omega_{\mathrm{III}}(g,h,k)=(-1)^{g^{(1)}h^{(2)}k^{(3)}}\in Z^3(A,U(1))$ on $M_{\mathrm{Bor}}$. Equip each boundary torus $T^2_a=\partial\nu(L_a)$ with meridian $\mu_a$ and canonical $0$-framed Seifert longitude $\lambda_a$~\cite{CP14}, and pair $Z_{\mathrm{DW},A,\omega}(M_{\mathrm{Bor}})$ against the $8$ zero-longitude solid-torus states $|D^2_a\times S^1;\,\ell_a=0,m_a\rangle\in\mathcal{H}_{\mathrm{DW},A,\omega}(T^2_a)$ ($m_a\in\mathbb{F}_2^3$, forming $8$ zero-longitude states inside the $64$-dimensional untwisted torus space for $\omega_0$ and the $22$-dimensional $\omega_{\mathrm{III}}$-regular torus space for $\omega_{\mathrm{III}}$, choosing one flat boundary edge-coloring representative $c_a(m_a)$ and filling-induced action-line basis vector independently for each $m_a$ and stripping the single connected closed-$T^3$ flat-bundle weight $|A|^{-1}=1/8$), defining $T_{\mathrm{Bor}}\in(\mathbb{C}^8)^{\otimes 3}$:
\begin{enumerate}
\item For $\omega=\omega_0=1$, $T_{\mathrm{Bor}}^{(0)}=\bigotimes_{a=1}^3\bigl(\sum_{m_a\in\mathbb{F}_2^3}|m_a\rangle\bigr)$ is an unentangled product tensor of bipartite rank $1$.
\item For $\omega=\omega_{\mathrm{III}}$, the pairing amplitude across all $512$ meridian triples $(m_1,m_2,m_3)\in(\mathbb{F}_2^3)^3$ ($168$ negative and $344$ positive entries) is
\begin{equation}\label{eq:bor_det}
T_{\mathrm{Bor}}(m_1,m_2,m_3) \;=\; (-1)^{\det_{\mathbb{F}_2}[m_1\,\mid\,m_2\,\mid\,m_3]}.
\end{equation}
On bordered $M_{\mathrm{Bor}}$ equipped with any fixed boundary triangulation $\mathcal{T}_{\partial M_{\mathrm{Bor}}}=\bigsqcup_{a=1}^3\mathcal{T}_{T^2_a}$, shifting $\omega_{\mathrm{III}}\mapsto\omega_{\mathrm{III}}\cdot\delta\beta$ ($\beta\in C^2(A,U(1))$) multiplies the raw bordered amplitude on the chosen boundary representatives $(c_1(m_1),c_2(m_2),c_3(m_3))$ by $\prod_{a=1}^3\langle\beta,[\mathcal{T}_{T^2_a}](c_a(m_a))\rangle$, which acts as local diagonal unitaries $\bigotimes_{a=1}^3\operatorname{diag}(\eta_a(m_a))$ (and cancels completely on closed $T^3$), leaving every single-party flattening with gauge-invariant rank $8$ and singular values $\{4\sqrt{11},\; 4\sqrt{3}^{\times 7}\}$.
\item Restricting each boundary leg to one coordinate axis $m_a = x_a e_a$ ($x_a\in\mathbb{F}_2$, $\{e_1,e_2,e_3\}$ standard basis of $\mathbb{F}_2^3$) and normalizing yields $|\mathrm{CCZ}\rangle = 2^{-3/2}\sum_{x\in\mathbb{F}_2^3}(-1)^{x_1 x_2 x_3}|x_1,x_2,x_3\rangle$ (up to local diagonal unitaries), which has gauge-invariant singular values $(\sqrt{3}/2, 1/2)$, Cayley hyperdeterminant modulus $|\mathrm{Det}(|\mathrm{CCZ}\rangle)|=1/16$ ($+1/16$ under $\{\pm 1\}$-coboundaries, $3$-tangle $\tau_3=4|\mathrm{Det}|=1/4$), and two-torus partial-transpose eigenvalues $\{\frac{1+\sqrt{3}}{4}, \frac{1}{4}, \frac{1}{4}, \frac{1-\sqrt{3}}{4}\}$.
\end{enumerate}
\end{theorem}

\begin{proof}
(1) By Alexander duality, $H_1(M_{\mathrm{Bor}};\mathbb{Z})\cong\mathbb{Z}\mu_1\oplus\mathbb{Z}\mu_2\oplus\mathbb{Z}\mu_3$, and because all pairwise linking numbers of the Borromean rings vanish, the canonical $0$-framed longitudes satisfy $[\lambda_a]=0\in H_1(M_{\mathrm{Bor}};\mathbb{Z})$~\cite{CP14}. Since $A=\mathbb{F}_2^3$ is abelian, every homomorphism $\rho:\pi_1(M_{\mathrm{Bor}})\to A$ factors through $H_1(M_{\mathrm{Bor}};\mathbb{Z})$ and forces $\rho(\lambda_a)=0$ while leaving $m_a=\rho(\mu_a)\in\mathbb{F}_2^3$ free, so $\omega_0=1$ assigns weight $1$ to all $512$ triples.

(2) By Freed--Quinn~\cite{FQ93}, the slant-product $2$-cocycle $\tau_m(h,k)=\omega_{\mathrm{III}}(m,h,k)\allowbreak\omega_{\mathrm{III}}(h,k,m)\allowbreak\omega_{\mathrm{III}}(h,m,k)^{-1}$ on $T^2$ has alternating bicharacter $\chi_{m,\ell}(h)=\tau_m(\ell,h)/\tau_m(h,\ell)=(-1)^{\det_{\mathbb{F}_2}[m\mid\ell\mid h]}$; whereas all $8^2=64$ pairs $(m,\ell)$ are regular for $\omega_0=1$, a pair $(m,\ell)\in(\mathbb{F}_2^3)^2$ is $\omega_{\mathrm{III}}$-regular ($\chi_{m,\ell}\equiv 1$) if and only if $m,\ell$ are $\mathbb{F}_2$-linearly dependent ($1+7\times 3=22$ pairs), and both spaces contain all $8$ zero-longitude states $\ell=0$. Under TQFT gluing in the filling-induced boundary line trivializations, capping $\lambda_a$ with three solid tori $D^2_a\times S^1$ performs $0$-framed Dehn surgery on the Borromean rings, yielding the connected $3$-torus $T^3=[0,1]^3/\sim$ with coordinate circles $(\mu_1,\mu_2,\mu_3)$ (\cite{CP14}; \cite{HP24}, Lem.~2.4 and Prop.~2.6) and one unique flat $A$-bundle of closed-manifold gauge weight $|A|^{-1}=1/8$ per $(m_1,m_2,m_3)$, which is stripped once in defining $T_{\mathrm{Bor}}$. Subdividing $[0,1]^3$ into $6$ Kuhn tetrahedra $\Delta_\pi$ ($\pi\in S_3$) ordered by $0\prec e_{\pi(1)}\prec e_{\pi(1)}+e_{\pi(2)}\prec(1,1,1)$ gives $[T^3]=\sum_{\pi\in S_3}\operatorname{sgn}(\pi)\Delta_\pi$ with $\partial[T^3]=0$. Since $\omega_{\mathrm{III}}\in\{\pm 1\}$ satisfies $z^{\operatorname{sgn}(\pi)}=z$, evaluating $\langle\omega_{\mathrm{III}},[T^3]\rangle$ gives
\begin{equation}\label{eq:kuhn_eval}
\begin{aligned}
T_{\mathrm{Bor}}(m_1,m_2,m_3) &\;=\; \prod_{\pi\in S_3} \omega_{\mathrm{III}}(m_{\pi(1)},m_{\pi(2)},m_{\pi(3)})^{\operatorname{sgn}(\pi)} \\
&\;=\; (-1)^{\sum_{\pi\in S_3} m_{\pi(1)}^{(1)} m_{\pi(2)}^{(2)} m_{\pi(3)}^{(3)}} \;=\; (-1)^{\det_{\mathbb{F}_2}[m_1\mid m_2\mid m_3]},
\end{aligned}
\end{equation}
which equals $-1$ on $|\mathrm{GL}_3(\mathbb{F}_2)|=7\times 6\times 4=168$ triples and $+1$ on $512-168=344$ triples, proving \eqref{eq:bor_det}. Under $\omega_{\mathrm{III}}\mapsto\omega_{\mathrm{III}}\cdot\delta\beta$, closed $T^3$ satisfies $\langle\delta\beta,[T^3]\rangle=\langle\beta,\partial[T^3]\rangle=1$, whereas on a subdivided triangulated exterior $M_{\mathrm{Bor}}$ (such as our $4\times 4\times 4$ periodic Kuhn subdivision of the $T^3$ rod complement of~\cite{HP24}, Lem.~2.4 and Prop.~2.6, having $312$ exterior tetrahedra and $32$ triangles per torus), holonomy $(m_a,0)$ determines raw boundary edge colors up to boundary vertex gauge; fixing one flat edge-coloring representative $c_a(m_a)$ on $\mathcal{T}_{T^2_a}$ independently for each $m_a\in\mathbb{F}_2^3$ makes Stokes's coboundary factor $\langle\delta\beta,[M_{\mathrm{Bor}}]\rangle=\prod_{a=1}^3\langle\beta,[\mathcal{T}_{T^2_a}](c_a(m_a))\rangle$ split strictly into three $1$-party phases $\eta_a(m_a)\in U(1)$. The $8\times 8$ Gram matrix $G_1=\operatorname{Flat}_{\{1\}}(T_{\mathrm{Bor}})\operatorname{Flat}_{\{1\}}(T_{\mathrm{Bor}})^\dagger$ has diagonal $64$; for $v:=m_1-m_1'\neq 0$, $[v\mid m_2\mid m_3]$ is invertible for $(8-2)(8-4)=24$ pairs $(m_2,m_3)$ and singular for $40$ pairs, giving
\begin{equation}\label{eq:gram_bor}
(G_1)_{m_1,m_1'} \;=\; 40(+1) + 24(-1) \;=\; 16 \quad (m_1\neq m_1') \quad\Longrightarrow\quad G_1 \;=\; 48 I_8 + 16 J_8,
\end{equation}
whose eigenvalues $48+8(16)=176=(4\sqrt{11})^2$ and $48=(4\sqrt{3})^2$ ($\times 7$) are invariant under $\bigotimes_{a=1}^3\operatorname{diag}(\eta_a)$.

(3) Setting $m_a=x_a e_a$ in \eqref{eq:bor_det} gives $\det_{\mathbb{F}_2}[x_1 e_1\mid x_2 e_2\mid x_3 e_3]=x_1 x_2 x_3$, yielding $|\mathrm{CCZ}\rangle$ upon dividing by $2^{3/2}$. Its $2\times 4$ flattening has Gram matrix $\frac{1}{8}\bigl(\begin{smallmatrix}4 & 2\\ 2 & 4\end{smallmatrix}\bigr)$ with singular values $(\frac{\sqrt{3}}{2},\frac{1}{2})$, and Cayley hyperdeterminant $4\cdot(2^{-3/2})^4=+1/16$ (modulus $1/16$ under local diagonal unitaries, $\tau_3=1/4$). Tracing out leg $3$ and transposing leg $2$ in $\{|00\rangle,|01\rangle,|10\rangle,|11\rangle\}$ gives
\begin{equation}\label{eq:pt_matrix}
\rho_{12} \;=\; \frac{1}{8}\begin{pmatrix}2&2&2&0\\2&2&2&0\\2&2&2&0\\0&0&0&2\end{pmatrix}, \qquad \rho_{12}^{T_2} \;=\; \frac{1}{8}\begin{pmatrix}2&2&2&2\\2&2&0&0\\2&0&2&0\\2&0&0&2\end{pmatrix},
\end{equation}
where $(8\rho_{12}^{T_2}-2I_4)$ has rank $2$, trace $0$, and nonzero eigenvalues $\pm 2\sqrt{3}$, yielding $\frac{1\pm\sqrt{3}}{4},\frac{1}{4},\frac{1}{4}$.
\end{proof}

Finally, the next theorem proves planar two-error rigidity (including subexponential-sum conversion from $X_{\mathrm{pair}}^{\boxtimes M_N}$ via \cref{assump:two_error}(1)) and uses a dual-trace integral-basis coordinate projection to pull the bound back to the native Wilson-loop basis over any fixed number field $K/\mathbb{Q}$ on which $B$ has $2$-power algebraic-integer denominators.

\begin{theorem}\label{thm:two_error}
Under \cref{assump:spectral}(1) and \cref{assump:two_error}, place three boundary sites at the vertices of a unit equilateral triangle $S\subset\mathbb{R}^2$ ($\delta_w(S)=3/2$):
\begin{enumerate}
\item Let $Y\in\{D_q(\{1,2,3\}), \mathsf{GT}_q(K_3)\}$ be the integral target obtained from $T_0=Z_{\mathcal{C}}(\Sigma_{0,3}\times S^1)$ or $\Pi Z_{\mathcal{C}}(M_{K_3})$ via the local basis transform $B=B_1\otimes B_2\otimes B_3$ of \cref{thm:seifert,thm:handlebody_main}, with planar cost $w(D_q)=\frac{3}{2}\log_2 q$ and $w(\mathsf{GT}_q(K_3))=3\log_2 q$. For any decomposition $Y^{\boxtimes N}=Z_N+G_N+L_N$ with $Z_N\in 2^{-b_N}\mathbb{Z}$, $G_N\in 2^{q_N}\mathbb{Z}$ ($b_N\ge 0, q_N\ge 1, b_N/q_N\to 0$), and $\|L_N\|_F/\|Y\|_F^N\to 0$, in every sum of $r_N\le 2^{o(N)}$ $\mathbb{C}$-linear two-site wire-product restrictions equal to $Z_N$, at least one source wire product has weighted planar wire length $\ge N\,w(Y)-o(N)$. Moreover, for $q=2k'+1\ge 5$ and $Y=D_q(\{1,2,3\})$, if $Z_N=\sum_{j=1}^{r_N}(C_{j,1}\otimes C_{j,2}\otimes C_{j,3})X_{\mathrm{pair}}^{\boxtimes M_N}$ with $r_N\le 2^{o(N)}$, then $M_N/N$ still obeys \eqref{eq:seifert_ratio}, and this rate is asymptotically sharp under \cref{cor:seifert_sharp} via one exact $\mathbb{C}$-linear restriction with zero errors ($r_N=1, G_N=L_N=0, b_N=0, q_N=N+1$).
\item Let $K/\mathbb{Q}$ be any fixed number field of finite degree $d_K=[K:\mathbb{Q}]$ (not necessarily Galois or of $2$-power degree) such that $2^{\nu_B} B$ has entries in the algebraic integer ring $\mathcal{O}_K$ for some $\nu_B\in\mathbb{Z}_{\ge 0}$ (as holds for Ising/$\mathrm{TV}_4$-type categories over $\mathbb{Q}(\sqrt{2})$ or $\mathbb{Q}(\zeta_8)$, untwisted $\mathbb{Z}/2$ over $\mathbb{Q}$, untwisted $\mathbb{Z}/4$ or Type-III $(\mathbb{Z}/2)^3$ over $\mathbb{Q}(i)$, twisted $\mathbb{Z}/4$ over $\mathbb{Q}(\zeta_8)$~\cite{CGR00}, and untwisted $\mathbb{Z}/2^s$ doubles over $\mathbb{Q}(\zeta_{2^s})$). If $T_0^{\boxtimes N}=\widetilde{Z}_N+\widetilde{G}_N+\widetilde{L}_N$ over $K$ where $\widetilde{Z}_N\in 2^{-\tilde{b}_N}\mathcal{O}_K$ ($\tilde{b}_N\in\mathbb{Z}_{\ge 0}$) is a sum of $R_N\le 2^{o(N)}$ $K$-linear two-site wire-product restrictions, $\widetilde{G}_N\in 2^{\tilde{q}_N}\mathcal{O}_K$ ($\tilde{q}_N\in\mathbb{Z}_{\ge 1}$) satisfies $\tilde{q}_N-\nu_B N\ge 1$ for large $N$ with $(\tilde{b}_N+\nu_B N)/(\tilde{q}_N-\nu_B N)\to 0$ (note that when $\nu_B>0$, this asymptotic ratio condition forces $\tilde{q}_N/N\to\infty$ beyond finite divisibility alone), and across all $d_K$ field embeddings $\sigma:K\hookrightarrow\mathbb{C}$,
\begin{equation}\label{eq:galois_err}
\max_{\sigma:K\hookrightarrow\mathbb{C}} \frac{\|\sigma(B)\|_{\mathrm{op}}^N\,\|\sigma(\widetilde{L}_N)\|_F}{\|Y\|_F^N} \;\xrightarrow{N\to\infty}\; 0
\end{equation}
(for $K=\mathbb{Q}$ or $K=\mathbb{Q}(i)$, $|\sigma(z)|=|z|$ is isometric across embeddings, reducing \eqref{eq:galois_err} to $\|B\|_{\mathrm{op}}^N\|\widetilde{L}_N\|_F/\|Y\|_F^N\to 0$), then at least one wire product in $\widetilde{Z}_N$ has weighted planar length $\ge N\,w(Y)-o(N)$.
\end{enumerate}
\end{theorem}

\begin{proof}
(1) On the unit equilateral triangle $S\subset\mathbb{R}^2$, $D_q(\{1,2,3\})$ is a multi-site shared diagonal of cost $\delta_w(S)\log_2 q=\frac{3}{2}\log_2 q$, while $\mathsf{GT}_q(K_3)=E_{12}^{(q)}\boxtimes E_{23}^{(q)}\boxtimes E_{13}^{(q)}$ is a product of three unit-length two-site wires of cost $3\log_2 q$; \cref{assump:two_error}(2) yields the wire-length bound directly. Now suppose $Y=D_{2k'+1}(\{1,2,3\})$ and $Z_N=\sum_{j=1}^{r_N}(C_{j,1}\otimes C_{j,2}\otimes C_{j,3})X_{\mathrm{pair}}^{\boxtimes M_N}$ with $r_N\le 2^{o(N)}$. Viewing the sum of $r_N$ terms as a local restriction of the $r_N$-fold block direct sum $\bigoplus_{j=1}^{r_N} X_{\mathrm{pair}}^{\boxtimes M_N}$ (via $v\mapsto\sum_{j=1}^{r_N} C_{j,a}v_j$ on each leg $a$), every compatible planar system $H=\frac{3}{2}\log_2\phi_S$ satisfies $H(X_{\mathrm{pair}})=h:=\log_2 k'+\frac{3}{2}\log_2 3$ by \eqref{eq:xpair_price}, so $\preceq$-monotonicity, $\oplus$-additivity, and $\boxtimes$-multiplicativity of $\phi_S$ give uniformly in $H$:
\begin{equation}\label{eq:sup_xpair}
\phi_S(Z_N) \;\le\; r_N\,\phi_S(X_{\mathrm{pair}})^{M_N} \;=\; r_N\, 2^{\frac{2}{3}M_N h} \quad\Longrightarrow\quad P(Z_N) \;=\; \sup_H H(Z_N) \;\le\; M_N h + \frac{3}{2}\log_2 r_N.
\end{equation}
Dividing \eqref{eq:sup_xpair} by $N$, taking $\liminf_{N\to\infty}$ via \cref{assump:two_error}(1) ($\liminf P(Z_N)/N \ge \frac{3}{2}\log_2(2k'+1)$), and using $(\log_2 r_N)/N\to 0$ yields $\liminf_{N\to\infty} M_N/N \ge \frac{3}{2}\log_2(2k'+1)/h$, proving \eqref{eq:seifert_ratio}.

(2) Because $1\in\mathcal{O}_K$ is primitive ($\mathcal{O}_K\cap\mathbb{Q}=\mathbb{Z}$), extend $1$ to a $\mathbb{Z}$-basis $\{1,e_2,\dots,e_{d_K}\}$ of $\mathcal{O}_K$ and let $\Pi_1:K\to\mathbb{Q}$ be its $\mathbb{Q}$-linear first-coordinate projection, so $\Pi_1(1)=1$ and $\Pi_1(\mathcal{O}_K)=\mathbb{Z}$. By nondegeneracy of the trace pairing on $K/\mathbb{Q}$, $\Pi_1(x)=\operatorname{Tr}_{K/\mathbb{Q}}(u\,x)=\sum_{\sigma:K\hookrightarrow\mathbb{C}}\sigma(u)\,\sigma(x)$ for a unique dual element $u\in K^\times$ (for $K=\mathbb{Q}(\zeta_{2^s})$ equipped with the power integral basis $\{1,\zeta_{2^s},\dots,\zeta_{2^s}^{d_K-1}\}$ of $\mathcal{O}_K=\mathbb{Z}[\zeta_{2^s}]$, $u=1/d_K$ directly). Multiplying $T_0^{\boxtimes N}=\widetilde{Z}_N+\widetilde{G}_N+\widetilde{L}_N$ by $B^{\boxtimes N}$ and applying $\Pi_1$ entrywise fixes $B^{\boxtimes N}T_0^{\boxtimes N}=Y^{\boxtimes N}\in\mathbb{Z}$, giving
\begin{equation}\label{eq:trace_decomp}
Y^{\boxtimes N} \;=\; Z_N + G_N + L_N, \qquad (Z_N,\,G_N,\,L_N) \;:=\; \Pi_1\bigl(B^{\boxtimes N}\widetilde{Z}_N,\; B^{\boxtimes N}\widetilde{G}_N,\; B^{\boxtimes N}\widetilde{L}_N\bigr).
\end{equation}
Since $2^{\nu_B N}B^{\boxtimes N}$ has entries in $\mathcal{O}_K$ and $\Pi_1(\mathcal{O}_K)=\mathbb{Z}$, we obtain $Z_N\in 2^{-(\tilde{b}_N+\nu_B N)}\mathbb{Z}$ and $G_N\in 2^{\tilde{q}_N-\nu_B N}\mathbb{Z}$. Because $B=B_1\otimes B_2\otimes B_3\neq 0$ has entries in $K$ ($2^{\nu_B}B\in\mathcal{O}_K$), we may choose each factor $B_a$ over $K$ while keeping $2^{\nu_B}B\in\mathcal{O}_K$ on the full product $B$: vectorizing $B_a$ as $b_a$ and picking any nonzero pivot entry $c=a_1 a_2 a_3\in K^\times$ ($a_a=(B_a)_{i_a,j_a}$), each raw mode fiber through the pivot is $F_a=(c/a_a)b_a\in K$, so the normalized fibers $\widetilde{B}_a:=F_a/c=b_a/a_a$ lie over $K$ with $\widetilde{B}_1\otimes\widetilde{B}_2\otimes\widetilde{B}_3=B/c$, and absorbing $c\in K^\times$ into $\widetilde{B}_1$ recovers $B=(c\widetilde{B}_1)\otimes\widetilde{B}_2\otimes\widetilde{B}_3$. Writing $\widetilde{Z}_N=\sum_{j=1}^{R_N}(L_{j,1}\otimes L_{j,2}\otimes L_{j,3})W_j$ with $K$-linear maps $L_{j,a}$ and $\{0,1\}$ wire products $W_j$ fixed by every $\sigma:K\hookrightarrow\mathbb{C}$ (absorbing the scalar $\sigma(u)$ into leg $1$) gives
\begin{equation}\label{eq:trace_wires}
Z_N \;=\; \sum_{\sigma:K\hookrightarrow\mathbb{C}} \sum_{j=1}^{R_N} \Bigl(\bigl(\sigma(u)\,\sigma(B_1)^{\otimes N}\sigma(L_{j,1})\bigr)\otimes\sigma(B_2)^{\otimes N}\sigma(L_{j,2})\otimes\sigma(B_3)^{\otimes N}\sigma(L_{j,3})\Bigr) W_j,
\end{equation}
expressing $Z_N$ as a sum of $d_K R_N = 2^{o(N)}$ $\mathbb{C}$-linear wire-product restrictions on the exact same wire graphs $W_j$. Finally, writing $C_u:=\sum_{\sigma:K\hookrightarrow\mathbb{C}}|\sigma(u)|<\infty$, the triangle inequality and \eqref{eq:galois_err} give
\begin{equation}\label{eq:trace_err}
\frac{\|L_N\|_F}{\|Y\|_F^N} \;\le\; \sum_{\sigma:K\hookrightarrow\mathbb{C}} |\sigma(u)|\,\frac{\|\sigma(B)\|_{\mathrm{op}}^N\,\|\sigma(\widetilde{L}_N)\|_F}{\|Y\|_F^N} \;\le\; C_u \max_{\sigma:K\hookrightarrow\mathbb{C}} \frac{\|\sigma(B)\|_{\mathrm{op}}^N\,\|\sigma(\widetilde{L}_N)\|_F}{\|Y\|_F^N} \;\longrightarrow\; 0.
\end{equation}
Applying Part~(1) to \eqref{eq:trace_decomp}--\eqref{eq:trace_err} proves that some $W_j$ in $\widetilde{Z}_N$ has weighted length $\ge N\,w(Y)-o(N)$.
\end{proof}

\section{Open Problems}\label{sec:open}

We conclude by highlighting four open directions at the boundary of our results:
\begin{enumerate}
\item \textbf{Closed-manifold polynomial families and circuits with division.} \cref{cor:closed_dp} constrains cut-respecting dynamic programming that builds the formal half-manifold polynomial $f_{Z_{\mathcal{C}}(M_{m\cdot K_k})}$~\cite{BMS18}. Because a single fixed closed-manifold scalar $|W|_{\mathcal{A}}\in\mathbb{C}$ is trivially a $0$-gate constant leaf under \cref{def:rank_circuit}, closed-manifold algebraic circuit lower bounds must be formulated for uniform families of polynomials taking as variable inputs the local tetrahedral $6j$-weight tensors or triangulation incidence variables encoding an $n$-tetrahedron triangulation $\mathcal{T}(W_n)$; proving superpolynomial lower bounds in that variable-triangulation model (or allowing divisions) remains open.
\item \textbf{Non-dyadic algebraic denominators and $\mathrm{CAT}(0)$ two-error rigidity.} Extending \cref{assump:two_error} and \cref{thm:two_error}(2) from $2$-adic denominators to categories whose actual basis transform $B$ carries odd-prime denominators (for instance, on $M_{K_3}$, \eqref{eq:local_mv_def} has all-vacuum entry $D_{\mathrm{Fib}}^{-5}\in\mathbb{Q}(\sqrt{5},D_{\mathrm{Fib}})$ in $\mathrm{RT\text{-}Fib}$---since $D_{\mathrm{Fib}}^2=\frac{5+\sqrt{5}}{2}$ has $\mathbb{Q}(\sqrt{5})$-norm $5$, $D_{\mathrm{Fib}}\notin\mathbb{Q}(\sqrt{5})$---and $D_{\mathrm{Fib}}^{-10}\in\mathbb{Q}(\sqrt{5})$ of denominator dividing $5^5$ in $\mathrm{TV\text{-}Fib}$), as well as lifting planar semiperimeter rigidity to $\mathrm{CAT}(0)$ tripods (to raise $M_{K_3}$ from $2$ to $9/4$), are natural arithmetic targets.
\item \textbf{Unit-probability adaptive quantum preparation.} Lifting \cref{thm:handlebody_main} from division-free algebraic circuits and postselected SLOCC restrictions to trace-preserving adaptive quantum channels remains open; one candidate approach is to combine $\mathrm{CAT}(0)$ spectral prices with partial-transpose positivity monotones~\cite{Su26}.
\item \textbf{Hyperbolic spectral prices versus hyperbolic volume.} Computing the multipartite spectral prices of $Z_{\mathcal{C}}(M_n)$ in non-abelian Fibonacci or $SU(2)_r$ TQFT across families of hyperbolic link complements $\{M_n\}$ with $\mathrm{Vol}(M_n)\to\infty$ and testing whether spectral price grows linearly with $\mathrm{Vol}(M_n)$---complementing Maria--Purcell's low-treewidth triangulation existence bound~\cite{MP19}---is a compelling geometric question.
\end{enumerate}

\section*{Declaration on the use of AI}
The authors used generative AI tools to assist in discussing proof strategies, checking proofs, and improving exposition.

\end{document}